\documentclass[%
 reprint,
superscriptaddress,
preprintnumbers,
 amsmath,amssymb,
 aps,prl,
]{revtex4-2}

\usepackage{pdfpages}
\usepackage{pgffor}
\makeatletter
\AtBeginDocument{\let\LS@rot\@undefined}
\makeatother

\usepackage[]{hyperref}

\usepackage{csquotes}

\usepackage{multirow}
\usepackage{booktabs}  

\usepackage{amsmath}
\usepackage{amsthm}
\usepackage{amssymb}
\usepackage{latexsym}
\usepackage{graphicx,times}

\newtheorem{solution}{Solution}

\def\rz{\ifmmode{I\hskip -3pt R}
    \else{\hbox{$I\hskip -3pt R$}}\fi}
\def\nz{\ifmmode{I\hskip -3pt N}
    \else{\hbox{$I\hskip -3pt N$}}\fi}
\def\gz{\ifmmode{Z\hskip -4.8pt Z}
    \else{\hbox{$Z\hskip -4.8pt Z$}}\fi}
\def\cz{\ifmmode{C\hskip -4.8pt\vrule height5.8pt\hskip6.3pt}
\else{\hbox{$C\hskip -4.8pt\vrule height6.0pt\hskip6.3pt$}}\fi}
\def\qz{\ifmmode{Q\hskip -5.0pt\vrule height6.0pt depth0pt
   \hskip6pt}
    \else{\hbox{$Q\hskip -5.0pt\vrule height6.0pt depth0pt
   \hskip6pt$}}\fi}

\newcommand{\beq}{\begin{equation}}
\newcommand{\bseqs}{\begin{subequations}}
\newcommand{\eseqs}{\end{subequations}}
\newcommand{\balign}{\begin{aligned}}
\newcommand{\ealign}{\end{aligned}}
\newcommand{\eeq}{\end{equation}}
\newcommand{\beql}{\begin{equation} \label}
\newcommand{\beqs}{\begin{equation}}
\newcommand{\eeqs}{\end{equation}}
\newcommand{\beas}{\begin{eqnarray*}}
\newcommand{\eeas}{\end{eqnarray*}}
\newcommand{\ber}{\begin{array}}
\newcommand{\eer}{\end{array}}
\newcommand{\becs}{\begin{cases}}
\newcommand{\eecs}{\end{cases}}
\newcommand{\bsplit}{\begin{split}}
\newcommand{\esplit}{\end{split}}

\newcommand{\leftm}{\left[\begin{array}}
\newcommand{\rightm}{\end{array}\right]}

\newcommand{\bfx}{{\mathbf x}}
\newcommand{\bfy}{{\mathbf y}}

\newcommand{\bbm}{\begin{bmatrix}}
\newcommand{\ebm}{\end{bmatrix}}

\newcommand{\Hhat}{\hat{H}}

\newcommand{\rhobar}{\bar{\rho}}

\newcommand{\That}{{\hat{T}}}

\newcommand{\pbar}{{\bar{p}}}

\newcommand{\phibar}{{\bar{\phi}}}

\newcommand{\bbR}{{\mathbb{R}}}

\newcommand{\half}{\frac{\;1}{\;2}}

\newcommand{\iif}{{{\rm if}}}

\usepackage{dcolumn}
\usepackage{bm}

\renewcommand{\rz}{\bbR}

\newcommand{\inter}{{\rm int}}

\newcommand{\eff}{{{\rm eff}}}

\renewcommand{\gz}{{\mathbb{Z}}}

\begin{document}

\preprint{To appear in Physical Review Materials (DOI:\href{https://doi.org/10.1103/kjq1-42jd}{10.1103/kjq1-42jd})}

\title{Emergent Nonlocal Dipolar Interactions and the Microscopic Origin of Size Scaling in Dielectric Breakdown}

\author{Pratik Khandagale}
 \email{pratik@lanl.gov}
\affiliation{Information Sciences Group (CAI-3), Computing and Artificial Intelligence Division, Los Alamos National Laboratory}

\author{Liping Liu}
 \email{liu.liping@rutgers.edu}
 \affiliation{Departments of Mathematics, and Mechanical and Aerospace Engineering, Rutgers University}

\author{Kaushik Dayal}
 \email{Kaushik.Dayal@cmu.edu}
 \affiliation{Department of Civil and Environmental Engineering, Carnegie Mellon University}
 \affiliation{Department of Mechanical Engineering, Carnegie Mellon University}
 \affiliation{Center for Nonlinear Analysis, Department of Mathematical Sciences, Carnegie Mellon University}

\author{Pradeep Sharma}
 \email{psharma@uh.edu}
 \affiliation{Departments of Physics, Mechanical and Aerospace Engineering, and the Materials Science and Engineering Program, University of Houston}


\date{\today}

\begin{abstract}
    Dielectric breakdown is a universal instability marking the catastrophic collapse of insulating order under strong electric fields, yet its puzzling size dependence has remained unresolved. The size effect fundamentally limits the design of modern electronics, energy storage devices, sensors, and actuators. We show that this size effect originates from emergent nonlocal dipolar interactions between microscopic breakdown sites. A minimal statistical mechanics model reveals that power-law interactions of the form $1/r^\alpha$ between coarse-grained dipolar clusters control the scaling of breakdown strength with system size. The classical dipolar case corresponds to $\alpha = 3$; deviations to higher values, arising from screening and microstructural constraints, explain the diverse size-scaling behaviors observed experimentally. The model quantitatively captures data across ceramics, hard polymers, and soft elastomers, yielding effective interaction exponents $3.0 \lesssim \alpha \lesssim 4.3$. Our results explain why, in soft elastomers, pre-stretching (which reduces sample thickness) increases breakdown strength. These results identify dielectric breakdown as an emergent nonlocal phenomenon and suggest new routes, through geometry, composition, or microstructural control, to tune breakdown strength and hence performance.
\end{abstract}

\maketitle


Dielectric breakdown, the abrupt and irreversible collapse of insulating behavior under a strong electric field, is a striking example of a collective instability in condensed matter systems. It governs the limits of electric-field-driven phenomena across vastly different contexts: from gate oxides in semiconductor devices \cite{wu2019facts, lombardo2005dielectric, palumbo2020review} and high-energy-density capacitors \cite{wang2021electroceramics, zhang2023design, singh2022enhanced} to ferroelectric ceramics \cite{cai2021dielectric}, electroactive polymers \cite{carpi2011dielectric, zhao2010theory, brochu2010advances, pelrine2000high}, and even biological membranes \cite{akinlaja1998breakdown,weaver1996theory} where field-induced pore formation occurs. Despite its century-long history \cite{wagner1922physical, hippel1931mechanismus, zener1934theory, von1937electric, frohlich1937theory, yamanouchi1999dielectric, ieda2007dielectric, shekhawat2011dielectric, li2016space, palumbo2020review, padovani2024dielectric, sahimi1998non}, a fundamental question remains unresolved: \emph{why does the breakdown strength systematically depend on the physical size of the dielectric?} Experimentally, the breakdown field $\bar{E}_{\mathrm{Br}}$ scales with thickness or system size $h$ as an inverse power law $\bar{E}_{\mathrm{Br}}\!\sim\! h^{-\alpha}$, yet the microscopic origin and material dependence of the exponent $\alpha$ have remained obscure.

Traditional explanations have invoked defect statistics, electrode effects, or local field enhancement to rationalize the observed scaling. While such approaches capture certain trends, they remain largely empirical and do not identify the underlying physical mechanism responsible for the universal power-law behavior seen across diverse materials. Our thesis is that, fundamentally, breakdown is not a purely local failure but a \emph{collective process}, involving long-range electrostatic interactions among microscopic regions that undergo localized breakdown. These interactions couple spatially separated sites through the internal field, giving rise to correlated avalanches of breakdown events analogous to critical phenomena in other non-equilibrium systems. The apparent size effect, therefore, reflects the degree to which these nonlocal interactions are screened within a given material.

\begin{figure}[htb!]
	\centering
    \includegraphics[width=0.95\columnwidth]{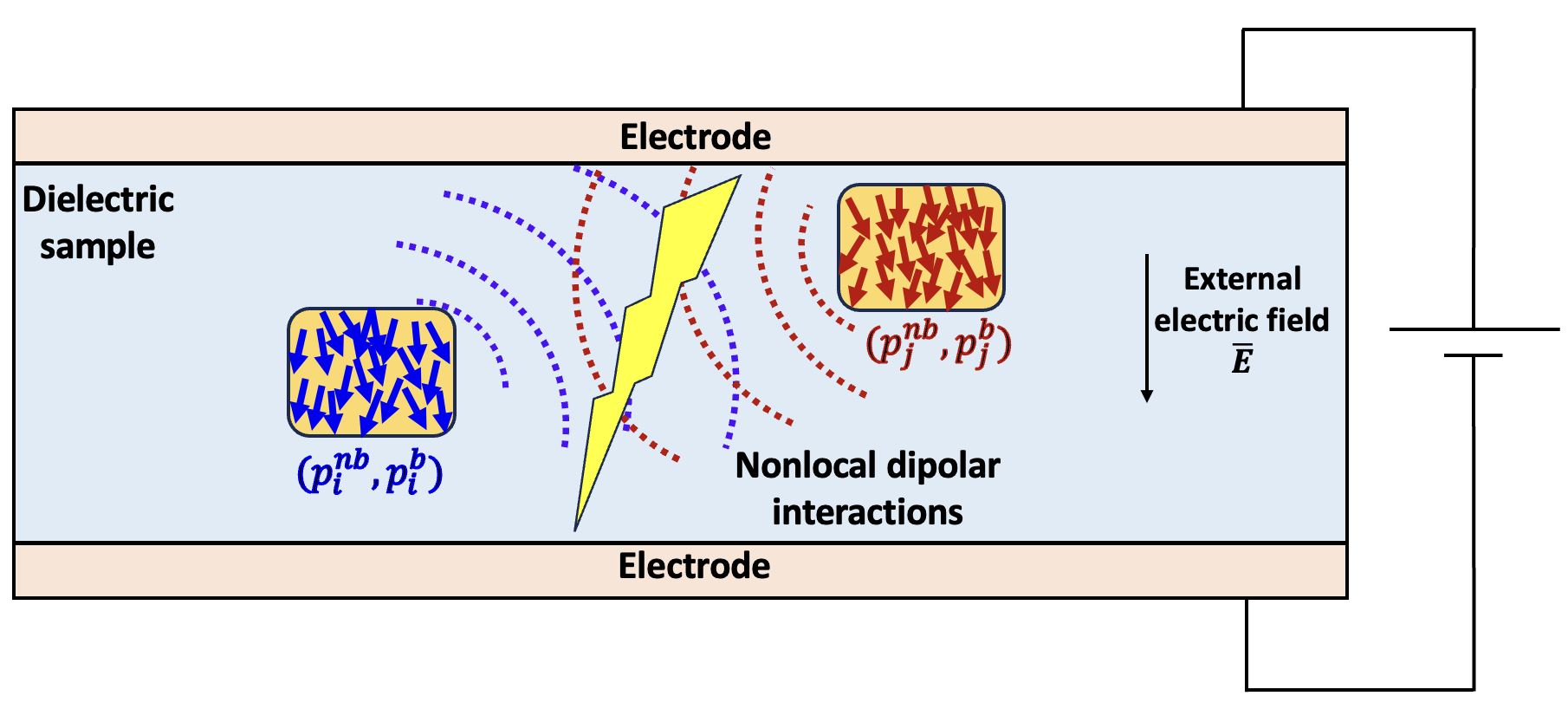}
    \caption{Schematic of a dielectric undergoing breakdown under an externally applied field. The microstate of the $i$-th breakdown site, consisting of a cluster of dipoles, is represented by the non-breakdown polarization $p^{nb}_i$ and the breakdown polarization $p^b_i$.
    }
\label{fig:interactions_artwork}
\end{figure}

Motivated by this physical picture, and extending our earlier statistical formulation for an unrelated topic of metal plasticity \cite{khandagale2024statistical} to the dielectric system, we develop a minimal \emph{statistical mechanics framework} in which microscopic breakdown sites interact via effective dipolar couplings (Fig. \ref{fig:interactions_artwork}) that decay as a power law $1/r^{\alpha}$. Each coarse-grained element represents a cluster of dipoles capable of being polarized under an applied field. The interaction exponent $\alpha$ quantifies the range of nonlocal coupling: when $\alpha = 3$, corresponding to the classical dipole--dipole law, and no size effect appears. Deviations from this ideal value, caused by screening, geometry, or microstructural disorder, break this balance and produce the experimentally observed scaling of breakdown strength with system size. By systematically coarse-graining these interactions, we derive analytic relations connecting $\alpha$ to the macroscopic scaling exponent and show that this framework unifies the diverse size effects observed in ceramics, hard polymers, and soft elastomers. The model also provides insight into the theoretical origin of the fractal nature observed in dielectric breakdown \cite{niemeyer1984fractal, arian1989crossover, hastings2001fractal, cafiero1997laplacian}.

\paragraph*{Statistical mechanical model.} 

We consider a macroscopic dielectric that has a linear (up to breakdown) polarization response, isotropic susceptibility $\chi$, and characteristic dimension $L$, subject to a uniform applied field $\bar{E}$. 
We discretize the body into $N=(L/\xi_c)^d$ distinct sites, where $\xi_c>0$ denotes the characteristic length-scale and $d$ the spatial dimension; each site represents a coarse-grained mesoscale unit comprising a cluster of atomic-scale dipoles.
The applied field $\bar{E}$ induces a local polarization $p$ at each site (Fig. \ref{fig:interactions_artwork}) that is largely aligned with $\bar{E}$, especially at the high fields near dielectric breakdown. 
Hence, we treat the electric field and polarization as scalars for notational clarity.

The polarization process in a dielectric solid near breakdown is complex, where dielectric, mechanical, as well as chemical effects intervene \cite {sahimi1998non}. This process is accompanied by both reversible polarization processes, in which total energy is conserved in a thermodynamic sense, and irreversible polarization processes, which dissipate energy, for example, by heating the dielectric sample near breakdown. Microscopically, the dielectric breakdown is recognized as a failure of dielectric order due to defects/disorder caused by the locally formed conducting elements during the breakdown process \cite{biswas2015statistical, chakrabarti1997statistical, garboczi1988linear, sahimi1998non}. 
In the presence of a \textit{conducting crack}, the electrostatic energy of an isotropic dielectric material changes by the amount $\left(- \bar{E} p^{cc} + 4 \Gamma^b c\right)$ \cite{garboczi1988linear, sahimi1998non}
where $p^{cc}$ is the polarization induced by the conducting crack, $\Gamma^b$ is the breakdown energy required to create a unit area of conducting crack (per unit length in the $z$ direction), and $c$ is the crack length \footnote{The change in electrostatic energy due to the presence of a conducting crack is also used to derive the Griffith-like criterion \cite{griffith1921vi} for nucleation and development of a single conducting crack in an isotropic dielectric \cite{garboczi1988linear}.}.
Following this, we hypothesize that near the dielectric breakdown threshold, the dielectric material forms conducting cracks as defect-like features at multiple local sites within the body, which ultimately lead to macroscopic dielectric breakdown. 
The polarization in the absence of a conducting crack at any site is referred to as non-breakdown polarization and is denoted by $p^{nb}$. Whereas, the polarization induced by the conducting cracks at any site is referred to as breakdown polarization and is denoted by $p^b$.
Hence, the total polarization $p$ at any site becomes $p=p^{nb}+p^{b}$, where a non-breakdown polarization $p^{nb}$ arises due to reversible effects and a breakdown polarization $p^{b}$ stems from the irreversible effects like nucleation and growth of conducting cracks \cite{sahimi1998non, garboczi1988linear}.

We first write the Hamiltonian of a single site undergoing breakdown.
The microstate of the $i$-th site is specified by the pair of polarization values $(p^{nb}_i, p_i^{b})$, where fluctuating quantities $p^{nb}_i$ and $p_i^{b}$ are assumed to be quantized by values $p_0$ and $p_\ast^{b}$, respectively.
We postulate a minimal Hamiltonian $\Hhat_i$ for the $i$-th local site as:
\beqs 
    \label{eq:HH0H1_first_paper}
    \begin{split}
    & \Hhat_i = (\Hhat_i)^{nb} + (\Hhat_i)^{b},\\
    & (\Hhat_i)^{nb} = \frac{v_c}{2} \left(\frac{1}{\chi \epsilon_0}\right) (p_i^{nb} )^2 - v_c \bar{E}  p_i^{nb}  ,\\
    & (\Hhat_i)^{b} =  - v_c \bar{E}  p_i^{b} + \gamma \xi_c ,
    \end{split}
\eeqs 
where $(\Hhat_i)^{nb}$ is the non-breakdown energy in the absence of a conducting crack and is equal to the sum of the electrostatic contribution $\left(\frac{v_c}{2} \left(\frac{1}{\chi \epsilon_0}\right) ( p^{nb}_i)^2 \right)$ in the linear polarization regime and the potential energy ($-v_c \bar{E}p_i^{nb}$) due to an externally applied field $\bar{E}$ \cite{liu2014energy}.
$(\Hhat_i)^b$ is the breakdown energy when conducting cracks are formed at the $i$-th site, similar to the one proposed in \cite{garboczi1988linear, sahimi1998non}, and it consists of potential energy ($-\bar{E}p^b_i$) due to an externally applied field $\bar{E}$ and the energy barrier $\gamma \xi_c$ to induce conducting cracks.
Assuming that $\gamma$ is proportional to the strength of the breakdown polarization, we set $\gamma(p_i^{b}) = \gamma_0 \big|\frac{p^b_i}{p^b_*}\big|$ with $\gamma_0>0$ an empirical constant. 
One may choose other nonlinear relationships between $\gamma$ and the breakdown polarization $p^b$ to model different mechanisms that lead to the formation of conducting cracks.
Here, $v_c=(\xi_c)^d$  is the volume of each site and $\epsilon_0$ is the electric constant.
The total Hamiltonian $H$ for the dielectric body becomes:
\beqs 
    \label{eq:HH0H1_paper}
    \begin{split}
    &H = \left( \sum_{i=1}^{N} \Hhat_i \right) + H^\inter, \quad   H^\inter =\half \sum_{i=1}^N \sum_{j=1}^N   J_{ij} p^{b}_ip^{b}_j,
    \end{split}
\eeqs 
where $\Hhat_i$ is a local site-wise contribution and $H^\inter$ is an interaction energy that consists of all pairwise electrostatic interactions between breakdown polarizations, with $J_{ij}=J(r_{ij})$ the interaction potential and $r_{ij}$ the separation between sites $i$ and $j$ \cite{hiley1965ising, low1994study}. 

Material-dependent parameters $p_0$, $p^b_*$, $\gamma_0$, and $\chi$ entering the minimal Hamiltonian in \eqref{eq:HH0H1_first_paper} can be connected to different microscopic mechanisms and material properties as follows. 
Quantized breakdown polarization $p^b_*$, isotropic susceptibility $\chi$, and parameter $\gamma_0$ would be physically related to the band gap and microscopic dielectric properties, such as the susceptibility of electrons to be excited from the valence band to the conduction band contributing to the local phase transition from the dielectric phase to the conducting crack. 
Quantized non-breakdown polarization $p_0$, a unit of polarization when no conducting cracks are formed, may depend on the valence band of the dielectric material that dictates quantized electron energy levels in the dielectric (insulating) phase \footnote{
Although estimating these parameters using only experiments or theory may seem challenging, our theory provides a way to estimate them by fitting the macroscopic polarization and dielectric breakdown response of the material obtained using our theory with the experimental data; see Fig. 3 and Fig. 2 in SI}.

\begin{figure}[htb!]
	\centering
\includegraphics[width=0.5\textwidth]{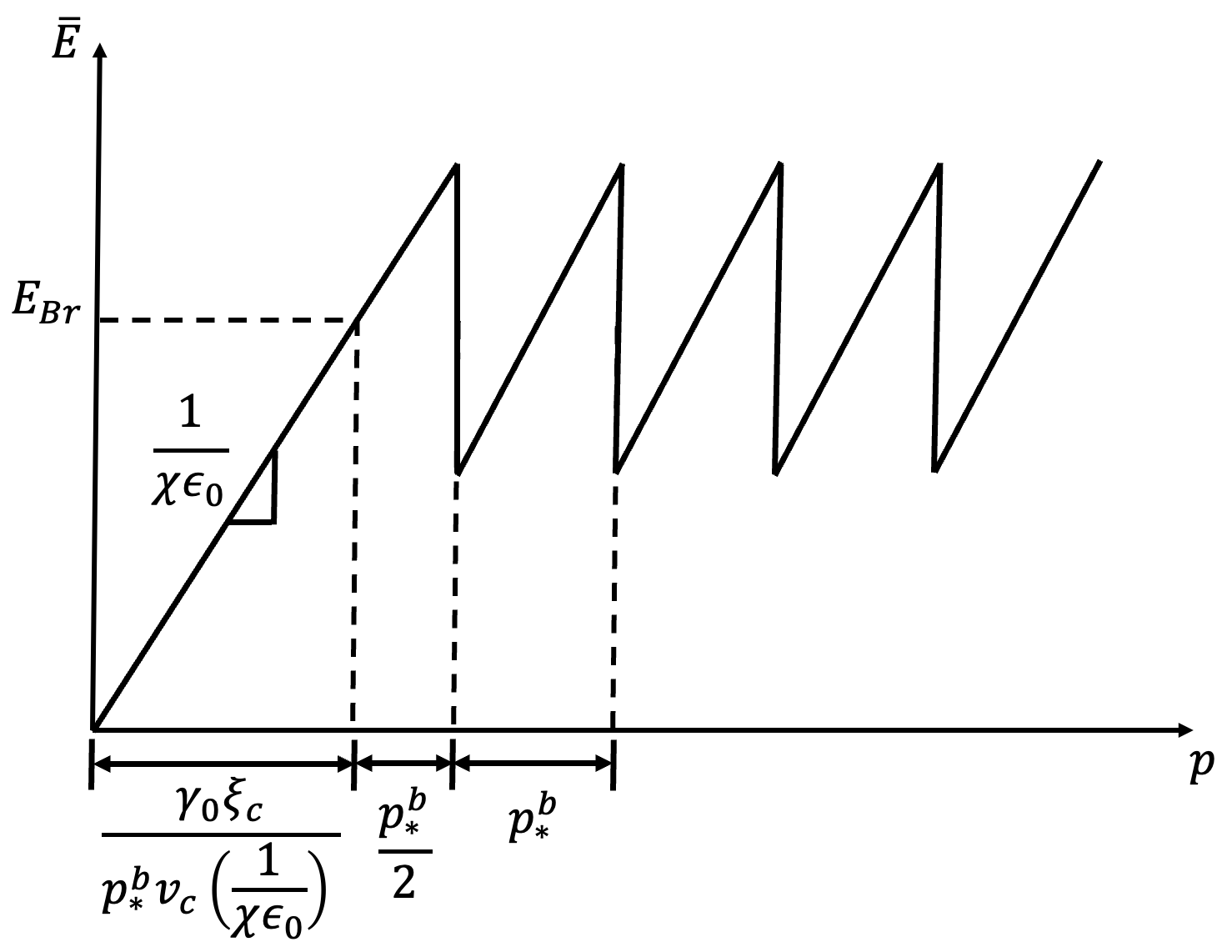}
    \caption{Microscopic dielectric breakdown behavior of a single site. }
\label{fig:microscopic_electric field_polarization}
\end{figure}

In the absence of thermal fluctuations and for the non-interaction case $(H^\inter=0)$, the equilibrium polarization state of each site under the application of the external electric field $\bar{E}$ is obtained by minimizing the total energy with respect to polarization $(p^{nb}, p^b)$ as \cite{khandagale2024statistical}: 
\beqs \label{eq:minHhat}
\min\{\Hhat(p^{nb}, p^{b}; \bar{E}):  p \in \rz, p^{b}\in p^{b}_\ast  \gz \}.
\eeqs 
The first order necessary condition for this minimization problem, $\frac{\partial \hat{H}}{\partial p}=0$, implies that 
applied  electric field $(\bar{E})$ is a discontinuous and piecewise linear function of polarization $p$, as illustrated in Figure \ref{fig:microscopic_electric field_polarization}.
The electric field $E_{Br}={\gamma_0 \xi_c\over v_c p^{b}_\ast}$
may be identified as the critical electric field for driving the site over the breakdown barrier $\gamma$ to initiate dielectric breakdown, and physically it may depend on the electric field required to excite electrons from the valence band to the conduction band in the dielectric material; it is also the breakdown electric field in the absence of (thermal or structural) fluctuations.

Using statistical mechanics, we pass from the microscopic model described by the Hamiltonian in ~\eqref{eq:HH0H1_paper} to a coarse-grained description of dielectric breakdown. 
We use a canonical ensemble with all sites at fixed effective temperature $T$, and consequently, the probability $P(q)$ of observing any microstate $q$ is governed by the Maxwell–Boltzmann distribution: 
\beqs\label{eq:max-boltz}
\begin{split}
P(q)  & = {1 \over Z} e^{-\beta H(q;\bar{E})} , \\
Z(\beta, N, \bar{E} ) & =\sum_{q} e^{-\beta H(q;\bar{E})},
\end{split}
\eeqs
where $\beta=1/(k_BT)$ and $Z$ is the partition function.
The free energy of the system is then given by
\beqs \label{eq:FZ0_manuscript}
    F(\beta, N, \bar{E} )=-k_BT\log Z(\beta, N,\bar{E} ).
\eeqs
The statistical averages of the polarizations are written as:
\beqs\label{eq:stat_avg_polarization}
\begin{split}
\left( \bar{p}^{nb}_i ,  \bar{p}^{b}_i \right) & :=\left(\langle p^{nb}_i(q)\rangle, \langle p^{b}_i(q)\rangle \right) \\
& =\left( \sum_{q} p^{nb}_i(q) P(q), \sum_{q} p^{b}_i(q) P(q) \right).
\end{split}
\eeqs
The quantization assumption of $p^{nb}_i$ and $p^b_i$ and the mean field approximation (used to simplify interaction energy) enable us to analytically evaluate the partition function $Z$, and hence the free energy in \eqref{eq:FZ0_manuscript} and average polarizations in \eqref{eq:stat_avg_polarization} (details in the supplemental material \cite{supplemental}).
The macroscopic non-breakdown and breakdown polarizations are defined as the averages:
\beqs \label{eq:epsbar}
(  \bar{p}^{nb} ,   \bar{p}^{b} )={1\over N}\sum_{i=1}^N(\bar{p}^{nb}_i, \bar{p}^{b}_i).
\eeqs 

To simplify the size effect analysis, we first pass from the discrete spatial description to a continuum, and introduce the number density $\rho(\bfx)$ and its statistical average $\bar{\rho}(\bfx)$, and express it in units of the breakdown polarization unit $p_\ast^{b}$. Specifically, $\rho(\bfx)$ satisfies the relation
 \beqs \label{eq:rhox_paper}
p^{b}_i= p_\ast^{b}v_c\rho(\bfx_i), \quad \bar{p}^{b}_i=\langle p^{b}_i \rangle=p_\ast^{b} v_c\rhobar(\bfx_i).
\eeqs
We define the field $\phi_i$ emerging via pairwise dipolar interactions between different sites \cite{khandagale2024statistical}:
\beqs \label{eq:phibarsum_paper}
\phi_i =\phi(\bfx_i)=  {1\over v_c}\sum_{j=1}^N  J_{ij}  p^{b}_j , \phibar_i  =\langle \phi_i\rangle = p_\ast^{b}\sum_{j=1}^N  J_{ij}  \rhobar_j .
\eeqs 
We obtain the average polarization at each site as (derivation in the supplemental material \cite{supplemental}):
\beqs\label{eq:p_bar_i_interaction_paper}
    \begin{split}
    & \pbar_i=\bar{p}^{nb}+\pbar_i^{b}, \\
    & \bar{p}^{nb}={ \bar{E}\over \left(\frac{1}{\chi \epsilon_0}\right)}, \quad  \bar{p}^{b}_i   ={p^{b}_\ast }   \omega(\hat{E}^\eff_i, \That),
    \end{split}
\eeqs 
where we have introduced the normalized quantities: temperature $\That = {k_BT\over   \gamma_0 \xi_c}$, applied field $\hat{E}={\bar{E}\over E_{Br}}$, and effective field $\hat{E}_i^\eff= \frac{\bar{E}- \phibar_i}{E_{Br}} $.
Quantity $\omega(\hat{E}, \That) $ has the physical interpretation as the number of ``\textit{polarizons}'' induced by the normalized field $\hat{E}$ and the temperature $\That$, and is given by
\beqs \label{eq:omegadef_paper}
    \omega (\hat{E}, \That)= {\sinh(\hat{E}/\That)\over \cosh(1/\That) -\cosh(\hat{E}/\That)}.
\eeqs
Polarizons can be thought of as quasi-particles that are excited by an applied field to carry the flow of breakdown polarization in the dielectric. 

Although the interaction between two point dipoles scales as $\frac{1}{r^3}$, the \textit{effective} interaction between sites --- which are clusters of numerous point dipoles, and screened --- is unknown \textit{a priori} \footnote{
    For example, the effective van der Waals interaction scaling between two macroscopic bodies vastly deviates from $1/r^6$ van der Waals interaction scaling between two neutral atoms, and it depends on the geometry and relative orientation of macroscopic bodies \cite{israelachvili2011intermolecular, parsegian2005van}.
}.
We model the dipolar interaction potential between microscopic breakdown sites using a piecewise power-law form, as:
\beqs \label{eq:Jalpha}
 J(\bfx)=  \becs
     J_{\rm core}(\bfx)\equiv0 &\iif\;|\bfx|<C\xi_c,\\
    { \Lambda_\alpha\over |\bfx |  ^\alpha };    &\iif\;|\bfx|\ge C \xi_c \\  
     \eecs
\eeqs 
where $\alpha$ is a material-dependent power law exponent of nonlocal interactions, $0<C<1$ is a dimensionless constant, and $\Lambda_\alpha$ denotes the interaction strength.
We neglect the role of the core interaction potential by setting $J_{\rm core}(\bfx)\equiv 0$.
We define $2s=\alpha-d$, where $s\geq 0$ parameterizes the degree of nonlocality.

We now identify the breakdown field $\bar{E}_{Br}$; we define it as the field at which the breakdown polarization, averaged over the body, reaches a critical value $\bar{p}^{b}_{\rm th}$:
\beqs \label{eq:sigmath_paper}
    {1\over |D|}\int_D p^b_* \rhobar^\ast(\bfx) =\bar{p}^{b}_{\rm th}, 
\eeqs
where $\rhobar^\ast$ is the threshold average breakdown polarization distribution, and $|D|=L^d$ denotes the volume of domain $D$. 
To express $\bar{E}$ in terms of $\rhobar$, we first obtain $v_c \rhobar  = \omega \left({ \bar{E}- \phibar \over E_{Br}},\That \right)$ using \eqref{eq:rhox_paper} and \eqref{eq:p_bar_i_interaction_paper}.
This relation defines a monotonic mapping of the form
${\bar{E}-\phibar\over E_{Br}}\mapsto \rhobar,$ 
which allows us to express $\bar{E}$ in terms of $\rhobar$ via the inverse function $m$:
\beqs \label{eq:mrhobar_paper}
    {\bar{E}-\phibar\over E_{Br}}= m(\rhobar),
\eeqs
where we omitted the explicit dependence on $\That$ for brevity. 
Here, the function $m\colon\rz\to \rz$ is analytic, independent of the domain $D$ of the dielectric body, and monotonically increases from $m(0)=0$ to  $m(\rhobar )\to 1$ as $\rhobar\to +\infty$ (Cf.  \eqref{eq:omegadef_paper}) \cite{khandagale2024statistical}.
Substituting the threshold value $\rhobar^\ast$ required for the breakdown into \eqref{eq:mrhobar_paper}
and considering $|D|\sim O(1)$, and performing a volume average, we obtain the breakdown field:
\beqs \label{eq:sigmabarF1_paper}
    \bar{E}_{Br}={1\over |D |} \int_D\Big[E_{Br} m(\rhobar^\ast)+\phibar[\rhobar^\ast]\Big],
\eeqs 
where $ {1\over |D |} \int_D m(\rhobar^\ast)\sim O(1)$.

To identify the size effect on the breakdown field, we adapt the size scaling analysis in \cite{khandagale2024statistical}, and consider scaling the domain $D$ by the linear factor $\lambda$:
\beqs
\label{eq:Drhotrans_paper}
   D \to D_\lambda=\lambda D=\{\bfy: \bfy=\lambda\bfx, \bfx\in D\}.
\eeqs 
Under this size transformation of the dielectric body, we identify that the breakdown field $\bar{E}_{Br}$ transforms as (details in the supplemental material \cite{supplemental}):
 \beqs\label{eq:sigmabarF2_paper}
\begin{split}
   \bar{E}_{Br}\to \bar{E}_{Br}^\lambda
   &= {1\over |D |} \int_{D } \Big[E_{Br} m(\rhobar^\ast)+\lambda^{-2s}\phibar[\rhobar^\ast]\Big].
      \end{split}
\eeqs 
When the sample is very large, i.e. $\lambda \to \infty$,  \eqref{eq:sigmabarF2_paper} implies that the breakdown field is given by $\bar{E}_{Br}^\infty=E_{Br}{1\over |D |} \int_{D } m(\rhobar^\ast) \approx E_{Br}$.
Inserting this relation in \eqref{eq:sigmabarF2_paper}, we obtain the size-scale dependence of the breakdown field as:
\beqs \label{eq:keyscaling0_paper}
\bar{E}_{Br}^\lambda-\bar{E}_{Br}^\infty = \lambda^{-2s} {1\over |D |} \int_{D } \phibar[\rhobar^\ast].
\eeqs 

\paragraph*{Results.}

\begin{figure}[htb!]
	\centering
    \includegraphics[width=0.99\columnwidth]{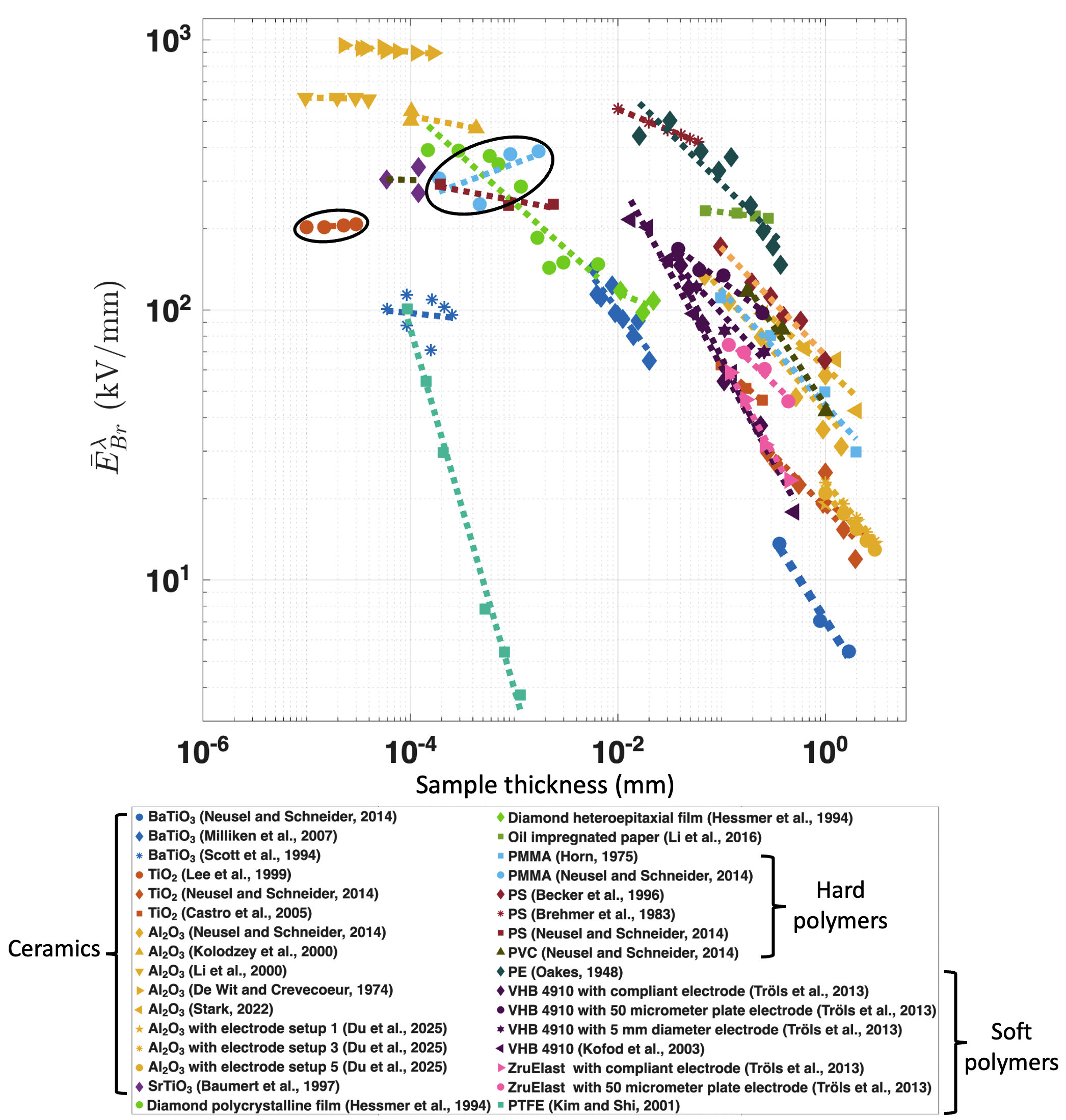}
    \caption{Size effect in dielectric breakdown strength, shown by a $\log-\log$ plot of dielectric breakdown strength against sample thickness for a variety of materials.
    Markers show experimental data, and dotted lines show the linear best fit using \eqref{eq:log_size_scale_1}.
    The soft polymers show a more pronounced size effect compared to ceramics and hard polymers.
    Outlier experimental data points circled in the figure correspond to the non-physical value of $\alpha<3$ for the non-local interaction regime $(\alpha = d + 2s)$ and hence instead suggest the presence of long-range interaction $(\alpha=d-2s)$ for spatial dimension $d=3$.    
    } 
\label{fig:size_scaling}
\end{figure}
\begin{figure}[htb!]
	\centering
    \includegraphics[width=0.5\textwidth]{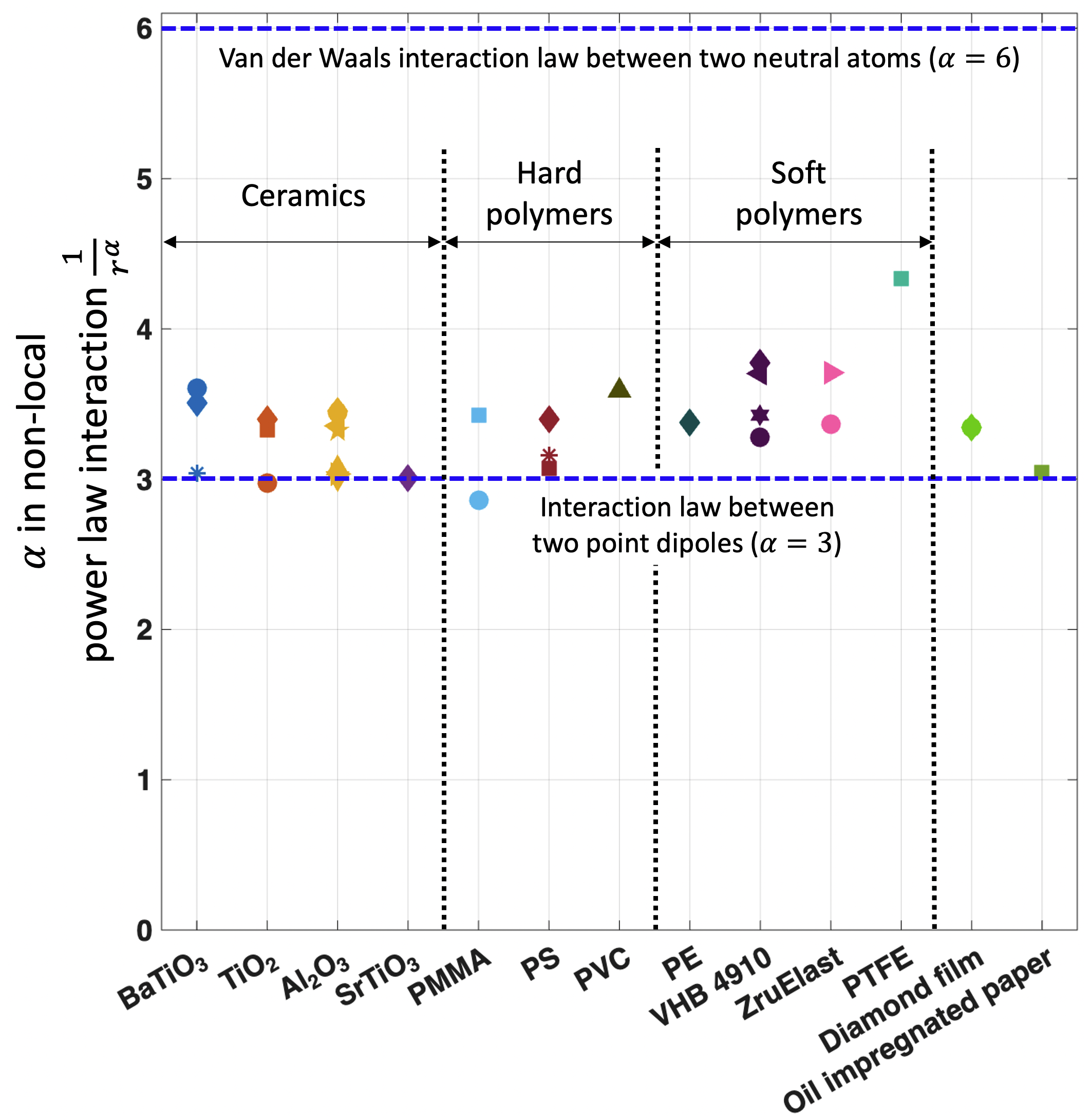}
    \caption{Effective power-law exponent $\alpha$ for the materials shown in Figure \ref{fig:size_scaling}.  
    The effective non-local interaction power law in 3-d varies from $\frac{1}{r^{3.006}}$ to $\frac{1}{r^{4.332}}$ over ceramics, hard polymers, and soft polymers. 
    Markers for $\alpha<3$ in this plot correspond to the circled outlier data points in Figure \ref{fig:size_scaling}.
    } 
\label{fig:alpha_diff_materials_fig}
\end{figure}

To understand the size effect, we consider an idealized thin dielectric film of thickness $t$ with an applied field in the thickness direction with strength $\bar{E}$.
At the large fields that are required near breakdown, the breakdown polarization at any site will predominantly be aligned with the applied field.
Using that the film is thin, in-plane lateral repulsive dipolar interactions are assumed to dominate over the attractive dipolar interactions along the thickness direction.
Hence, we consider that the net effective interaction is repulsive, i.e., $\Lambda_{\alpha}>0$ \footnote{
    Experimental results showing an increase in dielectric breakdown strength with decreasing dielectric sample thickness seem to confirm that the effective dipolar interactions between breakdown polarizations at different sites are repulsive. If this assumption of repulsive interactions is violated, we will get an anomalous size effect in dielectric breakdown strength.
}.
For repulsive interactions, we have $\phibar[\rhobar^*] > 0$ (see \eqref{eq:rhox_paper} and \eqref{eq:phibarsum_paper}), and hence the right side of \eqref{eq:keyscaling0_paper} is positive near dielectric breakdown.
Consequently, \eqref{eq:keyscaling0_paper} implies that the breakdown field increases as we decrease the sample size scale parameter $\lambda$. 
Taking the logarithm of \eqref{eq:keyscaling0_paper}, we get:
\beqs\label{eq:log_size_scale}
    \begin{split}
    & \log \bar{E}_{Br}^\lambda + \log\left(1- \frac{\bar{E}_{Br}^\infty}{\bar{E}_{Br}^\lambda} \right)  \\
    & = -2s \log \lambda + \log \left( {1\over |D |} \int_{D } \phibar[\rhobar^\ast] \right).
    \end{split}
\eeqs
Consider $\lambda= t/ t_0$, where $t_0$ is the base value of the dielectric sample thickness. We choose $t_0=1\text{mm}$ and analyze the size effect in the regime when $\lambda \lesssim 1$, i.e., when the dielectric sample thickness $t \lesssim 1 \text{mm}$. In this regime, we have $\frac{\bar{E}_{Br}^\infty}{\bar{E}_{Br}^\lambda} \ll 1$ (see \eqref{eq:keyscaling0_paper}), and hence we simplify \eqref{eq:log_size_scale} to obtain:
\beqs\label{eq:log_size_scale_1}
\log \bar{E}_{Br}^\lambda \approx -2s \log \lambda + \log \left( {1\over |D |} \int_{D } \phibar[\rhobar^\ast] \right).
\eeqs
Using the experimental data for $\bar{E}_{Br}^\lambda$ for various sample sizes, we fit a line for $\log \bar{E}_{Br}^\lambda$ against $\log \lambda$ for various materials. 
Using the slope $-2s$ of this linear fit, we obtain the power-law interaction parameter $\alpha=d+2 s$ for a range of dielectrics. We note that only the parameter $\alpha$ affects the slope of the linear fit for equation \eqref{eq:log_size_scale_1} to change the size scaling; however, other material parameters may only affect the breakdown strength via the integral term in \eqref{eq:log_size_scale_1}.

Figure \ref{fig:size_scaling} shows the experimental data and our linear fits for  $(\bar{E}^{\lambda}_{Br})$ plotted against sample thickness for a range of materials, including ceramics, hard polymers, and soft polymers.
For the broad range of materials considered, the linear fits show $0.003 \lesssim s \lesssim 0.666$.

Using this range of $s$ values, Figure \ref{fig:alpha_diff_materials_fig} plots $\alpha=d+2s$ for various materials \footnote{
    The citation information for the experimental data in Figure \ref{fig:alpha_diff_materials_fig} is provided in the table in the supplemental material \cite{supplemental}.
}.
We find that the effective non-local interaction in 3-d varies between $\frac{1}{r^{3.006}}$ and $\frac{1}{r^{4.332}}$ to explain the experimentally observed size effect for the materials considered.
Recalling that point dipoles interact as $\frac{1}{r^3}$, the inferred values of $\alpha>3$ indicate the screening of non-local interactions.
In particular, we find that soft polymeric materials generally have a more pronounced size effect (i.e., higher $\alpha$) in the breakdown field when compared to ceramics and hard polymers.
This finding suggests the reason for the significant increase in breakdown strength of soft elastomers that is achieved by pre-stretching them to reduce the elastomer thickness \cite{trols2013stretch, kofod2003actuation}.

We observe that the slope of the best-fit line in Figure \ref{fig:size_scaling} tends to zero as the sample size decreases.
This indicates that as the size decreases from $\text{mm}$ to $\mu\text{m}$ to $\text{nm}$, the screening effects decrease and the effective non-local interaction converges to the interaction between point dipoles. 
We also note that the circled experimental data points in Figure \ref{fig:size_scaling} correspond to $\alpha<3$ using the relation $\alpha = d+2s$ for the non-local interaction regime and spatial dimension $d=3$. This $\alpha<3$ value indicates a nonphysical case of stronger (or slower decay with distance $r$) dipolar interactions than interactions between two point dipoles. Hence, we anticipate that the dipolar interactions for these outlier data points may not be non-local but rather strongly long-range in nature, with the relation $\alpha=d-2s$ \cite{khandagale2024statistical}, which supports a positive slope in Figure \ref{fig:size_scaling}. 

We notice from Figure \ref{fig:alpha_diff_materials_fig} that a given material can have a range of inferred values for $\alpha$; we believe that this arises due to differences in material microstructure, processing, experimental setup, and so on (see Table I in the supplemental material \cite{supplemental}).
For example, for soft polymers, compliant electrodes appear to enhance the size effect compared to plate electrodes. 
Hence, the parameter $\alpha$ in our constitutive model serves as a material-system parameter (accounting for material microstructure, processing, experimental setup, etc.) that can be fitted to experimental data for different material systems to explain the observed size effect in the breakdown field. 
The chemistry and microstructure (e.g., local defects) of the material would affect the mediation of the nonlocal interactions between interacting dipolar clusters. Processing conditions of the material would affect the material’s local dielectric properties. Variations in the experimental setup, such as the type of electrodes used during the dielectric breakdown test, would change the electrostatic boundary effects, in turn affecting the screening and the effective nonlocal dipolar interactions. This explains why the effective nonlocal interaction parameter $\alpha$ depends not only on the material but also on its microstructure, processing, and the experimental setup conditions. 

An important future direction is developing a theoretical framework to predict the $\alpha$ value for a given material system so we can tailor its breakdown strength by varying material-system parameters. 
Addressing this problem requires accounting for the complex interplay between physical and electrostatic effects across atomic, microscopic, and macroscopic length scales and their effects on the screening of effective nonlocal dipolar interactions. 
In a simplified microscopic dielectric breakdown setting, one can aim to develop a theory to predict the $\alpha$ value from the material and its microstructure, processing, and experimental setup conditions using ab initio numerical simulations based on density functional theory or other atomic-scale models \cite{padovani2017microscopic, wang2025dynamic, mcpherson2012time, mcpherson2000complementary, lombardo2005dielectric}. Such theories can account for effects such as electron tunneling and band-gap collapse to model the formation of conducting cracks as defects under high electric fields that ultimately yield dielectric breakdown. Using such theoretical approaches or experimental studies on microscale material samples undergoing dielectric breakdown, one can analyze changes in polarization before and after the formation of conducting cracks to quantify breakdown polarization $p^b$, and study non-local electrostatic effects and their screening to predict the $\alpha$ parameter.

\paragraph*{Conclusions.}

Starting with a physical picture of interacting mesoscale sites that undergo dielectric breakdown, we showed that statistical mechanics can be used to coarse-grain and obtain a macroscopic continuum descriptor for dielectric breakdown and the emergent size effect. 
We discovered that the experimentally observed size effect in dielectric breakdown strength is dictated by the effective non-local electrostatic interaction between the mesoscale sites.
The non-local interactions in our statistical model also suggest that the macroscopic effective governing differential equation for dielectric breakdown is consequently fractional in nature \cite{khandagale2024statistical}, with a characteristic fractal length that has been observed in prior work \cite{niemeyer1984fractal, arian1989crossover, hastings2001fractal, cafiero1997laplacian}. 
Our work opens up new strategies to spatially pattern the breakdown strength by tuning the effective non-local interaction via, e.g.,  spatial variation in sample geometry or by creating metamaterials with other electric or magnetic materials. 
This could lead to advances in the functionality and reliability of dielectric materials in electronic devices, as well as their sensing, actuation, and energy harvesting capabilities. 
The model can also be extended to explicitly account for time and rate dependence using the principles of non-equilibrium statistical mechanics \cite{leadbetter2023statistical, huang2022predicting, kulkarni2023fluctuations, mathew2025active}, by deducing the laws that govern the behavior of \textit{polarizons} introduced in this work as the fundamental carrier of dielectric breakdown.

\begin{acknowledgments}
    We thank Carmel Majidi and Gal deBotton for useful discussions. Part of PK's work was performed at Los Alamos National Laboratory, operated by Triad National Security, LLC, for the National Nuclear Security Administration of the U.S. Department of Energy (Contract No. 89233218CNA000001) and supported by the Laboratory Directed Research and Development Project No. 20250391ER. KD acknowledges financial support of ARO (MURI W911NF-24-2-0184), NSF (DMS 2108784 and DMREF 1921857), and BSF (2018183). PS acknowledges support of NSF grant 2437028 and the Cullen Chair from the University of Houston. LL acknowledges NSF grant 2437029. This work has been approved for public release with LA-UR-25-30575.
\end{acknowledgments}

\paragraph*{Data Availability.}

The data that support the findings of this article are openly available in the literature or are included in this paper.

\nocite{*}
\bibliography{dielectric_breakdown} 

@article{khandagale2024statistical,
  title={Statistical mechanics of plasticity: Elucidating anomalous size-effects and emergent fractional nonlocal continuum behavior},
  author={Khandagale, Pratik and Liu, Liping and Sharma, Pradeep},
  journal={Journal of the Mechanics and Physics of Solids},
  volume={191},
  pages={105747},
  year={2024},
  publisher={Elsevier}
}

@article{khandagale2025statistical,
  title={Statistical mechanics of cell aggregates: explaining the phase transition and paradoxical piezoelectric behavior of soft biological tissues},
  author={Khandagale, Pratik and Lin, Hao and Liu, Liping and Sharma, Pradeep},
  journal={Soft Matter},
  year={2025},
  publisher={Royal Society of Chemistry}
}

@article{v1928theorie,
  title={Zur theorie der gesellschaftsspiele},
  author={v. Neumann, J},
  journal={Mathematische annalen},
  volume={100},
  number={1},
  pages={295--320},
  year={1928},
  publisher={Springer}
}

@article{leadbetter2023statistical,
  title={A statistical mechanics framework for constructing nonequilibrium thermodynamic models},
  author={Leadbetter, Travis and Purohit, Prashant K and Reina, Celia},
  journal={PNAS Nexus},
  volume={2},
  number={12},
  pages={pgad417},
  year={2023},
  publisher={Oxford University Press US}
}

@article{huang2022predicting,
  title={Predicting the unobserved: A statistical mechanics framework for non-equilibrium material response with quantified uncertainty},
  author={Huang, Shenglin and Graham, Ian R and Riggleman, Robert A and Arratia, Paulo E and Fitzgerald, Steve and Reina, Celia},
  journal={Journal of the Mechanics and Physics of Solids},
  volume={161},
  pages={104779},
  year={2022},
  publisher={Elsevier}
}

@article{mathew2025active,
  title={Active matter as the underpinning agency for extraordinary sensitivity of biological membranes to electric fields},
  author={Mathew, Anand and Kulkarni, Yashashree},
  journal={Proceedings of the National Academy of Sciences},
  volume={122},
  number={12},
  pages={e2427255122},
  year={2025},
  publisher={National Academy of Sciences}
}

@article{kulkarni2023fluctuations,
  title={Fluctuations of active membranes with nonlinear curvature elasticity},
  author={Kulkarni, Yashashree},
  journal={Journal of the Mechanics and Physics of Solids},
  volume={173},
  pages={105240},
  year={2023},
  publisher={Elsevier}
}

@article{hu2017dielectric,
  title={Dielectric and energy storage properties of BaTiO3--Bi (Mg1/2Ti1/2) O3 ceramic: influence of glass addition and biasing electric field},
  author={Hu, Qingyuan and Wang, Tong and Zhao, Luyang and Jin, Li and Xu, Zhuo and Wei, Xiaoyong},
  journal={Ceramics International},
  volume={43},
  number={1},
  pages={35--39},
  year={2017},
  publisher={Elsevier}
}

@article{gehringer2022evaluation,
  title={Evaluation of dielectric breakdown of BaTiO3 by novel indentation method},
  author={Gehringer, Maximilian and Bolat, Rizabek and Isaia, Daniel and Roedel, Juergen and Fulanovi{\'c}, Lovro},
  journal={Journal of the European Ceramic Society},
  volume={42},
  number={13},
  pages={5652--5658},
  year={2022},
  publisher={Elsevier}
}

@article{li2000breakdown,
  title={Breakdown mechanism of Al2O3 based metal-to-metal antifuses},
  author={Li, Wei-Tang and McKenzie, David R and McFall, William D and Zhang, Qi-Chu and Wiszniewski, Witold},
  journal={Solid-State Electronics},
  volume={44},
  number={9},
  pages={1557--1562},
  year={2000},
  publisher={Elsevier}
}

@article{baumert1997characterization,
  title={Characterization of sputtered barium strontium titanate and strontium titanate-thin films},
  author={Baumert, BA and Chang, L-H and Matsuda, AT and Tsai, T-L and Tracy, CJ and Gregory, RB and Fejes, PL and Cave, NG and Chen, W and Taylor, DJ and others},
  journal={Journal of applied physics},
  volume={82},
  number={5},
  pages={2558--2566},
  year={1997},
  publisher={American Institute of Physics}
}

@article{de1974dielectric,
  title={The dielectric breakdown of anodic aluminum oxide},
  author={De Wit, HJ and Crevecoeur, C},
  journal={Physics Letters A},
  volume={50},
  number={5},
  pages={365--366},
  year={1974},
  publisher={Elsevier}
}

@article{scott1994dielectric,
  title={Dielectric breakdown in high-$\varepsilon$ films for ULSI DRAMs: II. barium-strontium titanate ceramics},
  author={Scott, JF and Azuma, M and Paz de Araujo, CA and McMillan, LD and Scott, MC and Roberts, T},
  journal={Integrated ferroelectrics},
  volume={4},
  number={1},
  pages={61--84},
  year={1994},
  publisher={Taylor \& Francis}
}

@article{neusel2014size,
  title={Size-dependence of the dielectric breakdown strength from nano-to millimeter scale},
  author={Neusel, Claudia and Schneider, Gerold A},
  journal={Journal of the Mechanics and Physics of Solids},
  volume={63},
  pages={201--213},
  year={2014},
  publisher={Elsevier}
}

@article{kolodzey2000electrical,
  title={Electrical conduction and dielectric breakdown in aluminum oxide insulators on silicon},
  author={Kolodzey, James and Chowdhury, Enam Ahmed and Adam, Thomas N and Qui, Guohua and Rau, I and Olowolafe, Johnson Olufemi and Suehle, John S and Chen, Yuan},
  journal={IEEE Transactions on Electron Devices},
  volume={47},
  number={1},
  pages={121--128},
  year={2000},
  publisher={IEEE}
}

@article{brehmer1983elektrische,
  title={Elektrische Eigenschaften polymerer Festk{\"o}rper--Physikalische Grundlagen und technische Anwendungen. Teil II. Polymere Isolatoren und Dielektrika},
  author={Brehmer, L and Eberhardt, M and Konietzko, KD and B{\"o}hm, J and R{\"o}hr, L and Lerch, C and Winkler, H},
  journal={Acta Polymerica},
  volume={34},
  number={5},
  pages={287--298},
  year={1983},
  publisher={Wiley Online Library}
}

@article{campbell1997mosfet,
  title={MOSFET transistors fabricated with high permitivity TiO/sub 2/dielectrics},
  author={Campbell, Stephen A and Gilmer, David C and Wang, Xiao-Chuan and Hsieh, Ming-Ta and Kim, Hyeon-Seag and Gladfelter, Wayne L and Yan, Jinhua},
  journal={IEEE Transactions on Electron Devices},
  volume={44},
  number={1},
  pages={104--109},
  year={1997},
  publisher={IEEE}
}

@inproceedings{castro2005studies,
  title={Studies of dielectric breakdown under pulsed power conditions},
  author={Castro, P and Buchenauer, CJ and Gaudet, J and Schamiloglu, E},
  booktitle={2005 IEEE Pulsed Power Conference},
  pages={978--981},
  year={2005},
  organization={IEEE}
}

@article{oakes1948intrinsic,
  title={The intrinsic electric strength of polythene and its variation with temperature},
  author={Oakes, WG},
  journal={Journal of the Institution of Electrical Engineers-Part I: General},
  volume={95},
  number={85},
  pages={36--44},
  year={1948},
  publisher={IET}
}

@misc{becker1996kunststoff,
  title={Kunststoff Handbuch Polystyrol},
  author={Becker, Gerhard W and Braun, Dietrich and Gausepohl, H and Gellert, R},
  year={1996},
  publisher={Hanser}
}

@misc{horn1975book,
  title={Book Review: Kunststoff-Handbuch (Plastics Handbook). Vol 9. Polymethacrylate (Polymethacrylates). Edited by R. Vieweg and F. Esser. Carl Hanser Verlag, M{\"u}nchen 1975},
  author={Horn, Otto},
  year={1975},
  publisher={Wiley Online Library}
}

@article{milliken2007dependence,
  title={Dependence of breakdown field on dielectric (interelectrode) thickness in base-metal electroded multilayer capacitors},
  author={Milliken, Alexander D and Bell, Andrew J and Scott, James F},
  journal={Applied physics letters},
  volume={90},
  number={11},
  year={2007},
  publisher={AIP Publishing}
}

@book{griffiths2023introduction,
  title={Introduction to electrodynamics},
  author={Griffiths, David J},
  year={2023},
  publisher={Cambridge University Press}
}

@article{padovani2024dielectric,
  title={Dielectric breakdown of oxide films in electronic devices},
  author={Padovani, Andrea and La Torraca, Paolo and Strand, Jack and Larcher, Luca and Shluger, Alexander L},
  journal={Nature Reviews Materials},
  volume={9},
  number={9},
  pages={607--627},
  year={2024},
  publisher={Nature Publishing Group UK London}
}

@article{shen2019phase,
  title={Phase-field modeling and machine learning of electric-thermal-mechanical breakdown of polymer-based dielectrics},
  author={Shen, Zhong-Hui and Wang, Jian-Jun and Jiang, Jian-Yong and Huang, Sharon X and Lin, Yuan-Hua and Nan, Ce-Wen and Chen, Long-Qing and Shen, Yang},
  journal={Nature communications},
  volume={10},
  number={1},
  pages={1843},
  year={2019},
  publisher={Nature Publishing Group UK London}
}

@article{stark2022size,
  title={On the size dependence of the dielectric breakdown strength of solid insulators at room temperature},
  author={Stark, Sebastian},
  journal={Journal of the European Ceramic Society},
  volume={42},
  number={2},
  pages={462--471},
  year={2022},
  publisher={Elsevier}
}

@article{du2025dielectric,
  title={Dielectric breakdown test of monolithic ceramic: Effects of electrode and sample thickness},
  author={Du, Jishi and Zhang, Tao and Li, Xudong and Yang, Lin and Cheng, Yanlin and Tan, Xiaohua and Wang, Mengmeng and Xu, Ao and Fan, Yuchi},
  journal={Ceramics International},
  volume={51},
  number={3},
  pages={4074--4082},
  year={2025},
  publisher={Elsevier}
}

@article{trols2013stretch,
  title={Stretch dependence of the electrical breakdown strength and dielectric constant of dielectric elastomers},
  author={Tr{\"o}ls, Andreas and Kogler, Alexander and Baumgartner, Richard and Kaltseis, Rainer and Keplinger, Christoph and Schw{\"o}diauer, Reinhard and Graz, Ingrid and Bauer, Siegfried},
  journal={Smart Materials and Structures},
  volume={22},
  number={10},
  pages={104012},
  year={2013},
  publisher={IOP Publishing}
}

@article{kofod2003actuation,
  title={Actuation response of polyacrylate dielectric elastomers},
  author={Kofod, Guggi and Sommer-Larsen, Peter and Kornbluh, Roy and Pelrine, Ron},
  journal={Journal of intelligent material systems and structures},
  volume={14},
  number={12},
  pages={787--793},
  year={2003},
  publisher={Sage Publications}
}

@article{kim2002thickness,
  title={Thickness dependent dielectric strength of a low-permittivity dielectric film},
  author={Kim, HK and Shi, FG},
  journal={IEEE Transactions on Dielectrics and Electrical Insulation},
  volume={8},
  number={2},
  pages={248--252},
  year={2002},
  publisher={IEEE}
}

@article{lee1999effects,
  title={Effects of interfacial layer growth on the electrical characteristics of thin titanium oxide films on silicon},
  author={Lee, Byoung Hun and Jeon, Yongjoo and Zawadzki, Keith and Qi, Wen-Jie and Lee, Jack},
  journal={Applied physics letters},
  volume={74},
  number={21},
  pages={3143},
  year={1999}
}

@article{wu2019facts,
  title={Facts and myths of dielectric breakdown processes—Part I: Statistics, experimental, and physical acceleration models},
  author={Wu, Ernest Y},
  journal={IEEE Transactions on Electron Devices},
  volume={66},
  number={11},
  pages={4523--4534},
  year={2019},
  publisher={IEEE}
}

@article{lombardo2005dielectric,
  title={Dielectric breakdown mechanisms in gate oxides},
  author={Lombardo, Salvatore and Stathis, James H and Linder, Barry P and Pey, Kin Leong and Palumbo, Felix and Tung, Chih Hang},
  journal={Journal of applied physics},
  volume={98},
  number={12},
  year={2005},
  publisher={AIP Publishing}
}

@article{spinelli2017reliability,
  title={Reliability of NAND flash memories: Planar cells and emerging issues in 3D devices},
  author={Spinelli, Alessandro S and Monzio Compagnoni, Christian and Lacaita, Andrea L},
  journal={Computers},
  volume={6},
  number={2},
  pages={16},
  year={2017},
  publisher={MDPI}
}

@article{chen2016review,
  title={A review of emerging non-volatile memory (NVM) technologies and applications},
  author={Chen, An},
  journal={Solid-State Electronics},
  volume={125},
  pages={25--38},
  year={2016},
  publisher={Elsevier}
}

@article{wang2021electroceramics,
  title={Electroceramics for high-energy density capacitors: current status and future perspectives},
  author={Wang, Ge and Lu, Zhilun and Li, Yong and Li, Linhao and Ji, Hongfen and Feteira, Antonio and Zhou, Di and Wang, Dawei and Zhang, Shujun and Reaney, Ian M},
  journal={Chemical Reviews},
  volume={121},
  number={10},
  pages={6124--6172},
  year={2021},
  publisher={ACS Publications}
}

@article{zhang2023design,
  title={Design strategies of perovskite energy-storage dielectrics for next-generation capacitors},
  author={Zhang, Lei and Pu, Yongping and Chen, Min and Peng, Xin and Wang, Bo and Shang, Jing},
  journal={Journal of the European Ceramic Society},
  volume={43},
  number={14},
  pages={5713--5747},
  year={2023},
  publisher={Elsevier}
}

@article{singh2022enhanced,
  title={Enhanced dielectric strength and capacitive energy density of cyclic polystyrene films},
  author={Singh, Maninderjeet and Dong, Mei and Wu, Wenjie and Nejat, Roushanak and Tran, David K and Pradhan, Nihar and Raghavan, Dharmaraj and Douglas, Jack F and Wooley, Karen L and Karim, Alamgir},
  journal={ACS Polymers Au},
  volume={2},
  number={5},
  pages={324--332},
  year={2022},
  publisher={ACS Publications}
}

@book{carpi2011dielectric,
  title={Dielectric elastomers as electromechanical transducers: Fundamentals, materials, devices, models and applications of an emerging electroactive polymer technology},
  author={Carpi, Federico and De Rossi, Danilo and Kornbluh, Roy and Pelrine, Ronald Edward and Sommer-Larsen, Peter},
  year={2011},
  publisher={Elsevier}
}

@article{gao2020piezoelectric,
  title={Piezoelectric actuators and motors: materials, designs, and applications},
  author={Gao, Xiangyu and Yang, Jikun and Wu, Jingen and Xin, Xudong and Li, Zhanmiao and Yuan, Xiaoting and Shen, Xinyi and Dong, Shuxiang},
  journal={Advanced Materials Technologies},
  volume={5},
  number={1},
  pages={1900716},
  year={2020},
  publisher={Wiley Online Library}
}

@article{zhao2010theory,
  title={Theory of dielectric elastomers capable of giant deformation of actuation},
  author={Zhao, Xuanhe and Suo, Zhigang},
  journal={Physical review letters},
  volume={104},
  number={17},
  pages={178302},
  year={2010},
  publisher={APS}
}

@article{brochu2010advances,
  title={Advances in dielectric elastomers for actuators and artificial muscles},
  author={Brochu, Paul and Pei, Qibing},
  journal={Macromolecular rapid communications},
  volume={31},
  number={1},
  pages={10--36},
  year={2010},
  publisher={Wiley Online Library}
}

@article{pelrine2000high,
  title={High-speed electrically actuated elastomers with strain greater than 100\%},
  author={Pelrine, Ron and Kornbluh, Roy and Pei, Qibing and Joseph, Jose},
  journal={Science},
  volume={287},
  number={5454},
  pages={836--839},
  year={2000},
  publisher={American Association for the Advancement of Science}
}

@article{cai2021dielectric,
  title={Dielectric breakdown behavior of ferroelectric ceramics: The role of pores},
  author={Cai, Ziming and Feng, Peizhong and Zhu, Chaoqiong and Wang, Xiaohui},
  journal={Journal of the European Ceramic Society},
  volume={41},
  number={4},
  pages={2533--2538},
  year={2021},
  publisher={Elsevier}
}

@article{akinlaja1998breakdown,
  title={The breakdown of cell membranes by electrical and mechanical stress},
  author={Akinlaja, Johannes and Sachs, Frederick},
  journal={Biophysical journal},
  volume={75},
  number={1},
  pages={247--254},
  year={1998},
  publisher={Elsevier}
}

@article{weaver1996theory,
  title={Theory of electroporation: a review},
  author={Weaver, James C and Chizmadzhev, Yu A},
  journal={Bioelectrochemistry and bioenergetics},
  volume={41},
  number={2},
  pages={135--160},
  year={1996},
  publisher={Elsevier}
}

@article{wagner1922physical,
  title={The physical nature of the electrical breakdown of solid dielectrics},
  author={Wagner, Karl Willy},
  journal={Journal of the American Institute of Electrical Engineers},
  volume={41},
  number={12},
  pages={1034--1044},
  year={1922},
  publisher={IEEE}
}

@article{hippel1931mechanismus,
  title={Der Mechanismus des ``elektrischen'' Durchschlages in festen Isolatoren. I},
  author={Hippel, A v},
  journal={Zeitschrift f{\"u}r Physik},
  volume={67},
  number={11},
  pages={707--724},
  year={1931},
  publisher={Springer}
}

@article{zener1934theory,
  title={A theory of the electrical breakdown of solid dielectrics},
  author={Zener, Clarence},
  journal={Proceedings of the Royal Society of London. Series A, Containing Papers of a Mathematical and Physical Character},
  volume={145},
  number={855},
  pages={523--529},
  year={1934},
  publisher={The Royal Society London}
}

@article{von1937electric,
  title={Electric breakdown of solid and liquid insulators},
  author={Von Hippel, Artur},
  journal={Journal of Applied Physics},
  volume={8},
  number={12},
  pages={815--832},
  year={1937},
  publisher={AIP Publishing}
}

@article{frohlich1937theory,
  title={Theory of electrical breakdown in ionic crystals},
  author={Fr{\"o}hlich, Herbert},
  journal={Proceedings of the Royal Society of London. Series A-Mathematical and Physical Sciences},
  volume={160},
  number={901},
  pages={230--241},
  year={1937},
  publisher={The Royal Society London}
}

@article{yamanouchi1999dielectric,
  title={Dielectric breakdown of the insulating Charge-Ordered state in La 2- x Sr x NiO 4},
  author={Yamanouchi, S and Taguchi, Y and Tokura, Y},
  journal={Physical Review Letters},
  volume={83},
  number={26},
  pages={5555},
  year={1999},
  publisher={APS}
}

@article{ieda2007dielectric,
  title={Dielectric breakdown process of polymers},
  author={Ieda, Masayuki},
  journal={IEEE Transactions on Electrical Insulation},
  number={3},
  pages={206--224},
  year={2007},
  publisher={IEEE}
}

@article{shekhawat2011dielectric,
  title={Dielectric breakdown and avalanches at nonequilibrium metal-insulator transitions},
  author={Shekhawat, Ashivni and Papanikolaou, Stefanos and Zapperi, Stefano and Sethna, James P},
  journal={Physical Review Letters},
  volume={107},
  number={27},
  pages={276401},
  year={2011},
  publisher={APS}
}

@article{li2016space,
  title={Space charge modulated electrical breakdown},
  author={Li, Shengtao and Zhu, Yuanwei and Min, Daomin and Chen, George},
  journal={Scientific reports},
  volume={6},
  number={1},
  pages={32588},
  year={2016},
  publisher={Nature Publishing Group UK London}
}

@article{palumbo2020review,
  title={A review on dielectric breakdown in thin dielectrics: silicon dioxide, high-k, and layered dielectrics},
  author={Palumbo, Felix and Wen, Chao and Lombardo, Salvatore and Pazos, Sebastian and Aguirre, Fernando and Eizenberg, Moshe and Hui, Fei and Lanza, Mario},
  journal={Advanced Functional Materials},
  volume={30},
  number={18},
  pages={1900657},
  year={2020},
  publisher={Wiley Online Library}
}

@article{niemeyer1984fractal,
  title={Fractal dimension of dielectric breakdown},
  author={Niemeyer, Lucian and Pietronero, Luciano and Wiesmann, Hans J},
  journal={Physical Review Letters},
  volume={52},
  number={12},
  pages={1033},
  year={1984},
  publisher={APS}
}

@article{arian1989crossover,
  title={Crossover scaling from multifractal theory: Dielectric breakdown with cutoffs},
  author={Arian, Eyal and Alstr{\o}m, Preben and Aharony, Amnon and Stanley, H Eugene},
  journal={Physical review letters},
  volume={63},
  number={19},
  pages={2005},
  year={1989},
  publisher={APS}
}

@article{hastings2001fractal,
  title={Fractal to nonfractal phase transition in the dielectric breakdown model},
  author={Hastings, MB},
  journal={Physical Review Letters},
  volume={87},
  number={17},
  pages={175502},
  year={2001},
  publisher={APS}
}

@article{cafiero1997laplacian,
  title={Laplacian Fractal Growth in Media with Quenched Disorder},
  author={Cafiero, R and Gabrielli, A and Marsili, M and Pietronero, L and Torosantucci, L},
  journal={Physical review letters},
  volume={79},
  number={8},
  pages={1503},
  year={1997},
  publisher={APS}
}

@book{israelachvili2011intermolecular,
  title={Intermolecular and surface forces},
  author={Israelachvili, Jacob N},
  year={2011},
  publisher={Academic press}
}

@book{parsegian2005van,
  title={Van der Waals forces: a handbook for biologists, chemists, engineers, and physicists},
  author={Parsegian, V Adrian},
  year={2005},
  publisher={Cambridge university press}
}

@article{sahimi1998non,
  title={Non-linear and non-local transport processes in heterogeneous media: from long-range correlated percolation to fracture and materials breakdown},
  author={Sahimi, Muhammad},
  journal={Physics Reports},
  volume={306},
  number={4-6},
  pages={213--395},
  year={1998},
  publisher={Elsevier}
}

@book{biswas2015statistical,
  title={Statistical physics of fracture, breakdown, and earthquake: effects of disorder and heterogeneity},
  author={Biswas, Soumyajyoti and Ray, Purusattam and Chakrabarti, Bikas K},
  year={2015},
  publisher={John Wiley \& Sons}
}

@book{chakrabarti1997statistical,
  title={Statistical physics of fracture and breakdown in disordered systems},
  author={Chakrabarti, Bikas K and Benguigui, Lucien-Gilles},
  number={55},
  year={1997},
  publisher={Oxford University Press}
}

@article{garboczi1988linear,
  title={Linear dielectric-breakdown electrostatics},
  author={Garboczi, EJ},
  journal={Physical Review B},
  volume={38},
  number={13},
  pages={9005},
  year={1988},
  publisher={APS}
}

@article{griffith1921vi,
  title={VI. The phenomena of rupture and flow in solids},
  author={Griffith, Alan Arnold},
  journal={Philosophical transactions of the royal society of london. Series A, containing papers of a mathematical or physical character},
  volume={221},
  number={582-593},
  pages={163--198},
  year={1921},
  publisher={The royal society London}
}

@article{hiley1965ising,
  title={The Ising model with long-range interactions},
  author={Hiley, BJ and Joyce, GS},
  journal={Proceedings of the Physical Society},
  volume={85},
  number={3},
  pages={493--507},
  year={1965}
}

@article{low1994study,
  title={Study of an Ising model with competing long-and short-range interactions},
  author={L{\"o}w, Ute and Emery, Victor J and Fabricius, Klaus and Kivelson, Stever A},
  journal={Physical Review Letters},
  volume={72},
  number={12},
  pages={1918},
  year={1994},
  publisher={APS}
}

@article{liu2014energy,
  title={An energy formulation of continuum magneto-electro-elasticity with applications},
  author={Liu, Liping},
  journal={Journal of the Mechanics and Physics of Solids},
  volume={63},
  pages={451--480},
  year={2014},
  publisher={Elsevier}
}

@article{hessmer1994correlation,
  title={Correlation between breakdown voltage and structural properties of polycrystalline and heteroepitaxial CVD diamond films},
  author={Hessmer, Rainer and Schreck, Matthias and Geier, Stephan and Stritzker, Bernd},
  journal={Diamond and Related Materials},
  volume={3},
  number={4-6},
  pages={951--956},
  year={1994},
  publisher={Elsevier}
}

@article{padovani2017microscopic,
  title={A microscopic mechanism of dielectric breakdown in SiO2 films: An insight from multi-scale modeling},
  author={Padovani, A and Gao, DZ and Shluger, AL and Larcher, L},
  journal={Journal of Applied physics},
  volume={121},
  number={15},
  year={2017},
  publisher={AIP Publishing}
}

@article{wang2025dynamic,
  title={Dynamic atomic-scale electron avalanche breakdown in solid dielectrics},
  author={Wang, Jian and Shen, Zhong-Hui and Li, Wei and Liu, Run-Lin and Duan, Yu-Lin and Shen, Yang and Liu, Han-Xing and Nan, Ce-Wen},
  journal={Nature Communications},
  volume={16},
  number={1},
  pages={6465},
  year={2025},
  publisher={Nature Publishing Group UK London}
}

@article{mcpherson2000complementary,
  title={Complementary model for intrinsic time-dependent dielectric breakdown in SiO 2 dielectrics},
  author={McPherson, JW and Khamankar, RB and Shanware, Arti},
  journal={Journal of Applied Physics},
  volume={88},
  number={9},
  pages={5351--5359},
  year={2000},
  publisher={American Institute of Physics}
}

@article{mcpherson2012time,
  title={Time dependent dielectric breakdown physics--Models revisited},
  author={McPherson, Joe W},
  journal={Microelectronics Reliability},
  volume={52},
  number={9-10},
  pages={1753--1760},
  year={2012},
  publisher={Elsevier}
}

@misc{supplemental,
note = {See Supplemental Material at [URL] for detailed derivations and additional results.}
}

\onecolumngrid
\clearpage



\section*{Supplementary material}

# Supplemental Material :
# Emergent Nonlocal Dipolar Interactions and the Microscopic Origin of Size Scaling in Dielectric Breakdown


Pratik Khandagale, Liping Liu, Kaushik Dayal, Pradeep Sharma


We extend our earlier developed statistical model for plasticity [1] for the breakdown of a dielectric solid. The mathematical structure of derived equations for dielectric breakdown remain similar to the mechanical case of metal plasticity in [1], signifying the universality in the emerging macroscopic behavior and the size effect using statistical mechanics while accounting for the non-local interactions. We show the derivation of equations for the dielectric breakdown for completeness.

## ENERGETICS OF UNIFORM STATES

We first describe the microscopic kinematics and energetics of a single element site in the dielectric body. Consider a representative site in $d$-dimensional space, say, $[0, \xi_c]^d$, where $\xi_c > 0$ denotes the characteristic length-scale. For simplicity, we adopt geometrically linear kinematics and decompose the total polarization $p$ at each site into two components: a non-breakdown polarization $p^{nb}$ which is reversible in nature, and a breakdown polarization $p^b$ that is irreversible in nature as:

$$p = p^{nb} + p^b.$$

Both $p^{nb}$ and $p^b$ in each site are assumed to be fluctuating and homogeneous within the site. We consider the dielectric body to be a linear and isotropic dielectric. Under the application of electric field $\bar{E}$, we propose that the total energy (or Hamiltonian) of a single site as a function of non-breakdown and breakdown polarizations $(p^{nb}, p^b)$ can be written, analogous to the one introduced in [1] for mechanical case, as:

$$\hat{H}(p^{nb}, p^b; \bar{E}) = v_c \big[ \frac{1}{2} \left( \frac{1}{\chi \epsilon_0} \right) (p^{nb})^2 - \bar{E} p \big] + \gamma(p^b) \xi_c, \tag{1}$$

where $\chi$ is the electric susceptibility of dielectric material, and $\epsilon_0$ is the electric constant, $v_c = (\xi_c)^d$ is the volume of the element site. Physically, we recognize $\hat{H}$ as the sum of the polarization energy in non-breakdown regime $\left( \frac{1}{2} \left( \frac{1}{\chi \epsilon_0} \right) (p^{nb})^2 \right)$, potential energy $(-\bar{E} p)$ associated with applied electric field $\bar{E}$, and the energy barrier $\gamma(p^b) \xi_c$ required to induce breakdown polarization $p^b$ by forming conducting cracks as defect-like features [2, 3].

The admissible breakdown polarization is *a priori* assumed to be discretized in its fine-grained resolution $p^b_*$ as:

$$p^b = k p^b_* \quad (k \in \mathbb{Z}). \tag{2}$$

Our aim here is to develop a minimal statistical model for dielectric breakdown while accounting for microscopic mechanisms during breakdown. Hence, we will not specify the value of single unit of breakdown polarization $p^b_*$, however, it can be associated with the strength of an elementary dipole moment in an atomistic viewpoint.

To ensure symmetry and stability, we require that the energy barrier force function (or energy barrier per unit length) $\gamma = \gamma(p^b)$ satisfies [1]:

(i) $\gamma(0) = 0$, and $\gamma(p^b) > 0$ if $p^b \neq 0$;

(ii) $\gamma(-p^b) = \gamma(p^b)$.

A few possible choices of energy barrier function for breakdown polarization are [1]:

1. A minimal linear model:

$$\gamma(p^b) = \gamma_0 Q \left( \frac{p^b}{p^b_*} \right), \qquad Q(x) = |x|, \tag{3}$$

   where $\gamma_0 \geq 0$ is some empirical coefficient.

2. More generally, a polynomial form:

$$\begin{aligned} &\gamma(p^b) = \gamma_0 A \left( \frac{p^b}{p^b_*} \right), \\ &A(x) = |x| + \sum_{n=1}^{\infty} c_n |x|^{n+1} = |x| + c_1 |x|^2 + \cdots. \end{aligned} \tag{4}$$

3. Piecewise linear form in order to accommodate various physical mechanisms of dielectric breakdown at different stages of polarization:

$$\begin{aligned} &\gamma(p^b) = \gamma_0 S \left( \frac{p^b}{p^b_*} \right), \\ &S(x) = \begin{cases} x & \text{if } 0 < x \leq x_1, \\ c_1(x - x_1) + x_1 & \text{if } x_1 < x \leq x_2, \\ \qquad \vdots & \qquad \vdots \end{cases} \end{aligned} \tag{5}$$

Each of these functional forms of energy barrier (3)-(5) can be used to represent a variety of physical mechanisms leading to breakdown at different stages, including generation of individual defects (often called traps), ionic diffusion [4], collision ionization [5], electrical-thermal-mechanical breakdown processes [6], etc. For the minimal model, we proceed with the energy barrier $\gamma = \gamma(p^b)$ as given by (3) at the phenomenological level, without associating it with a particular breakdown mechanism.

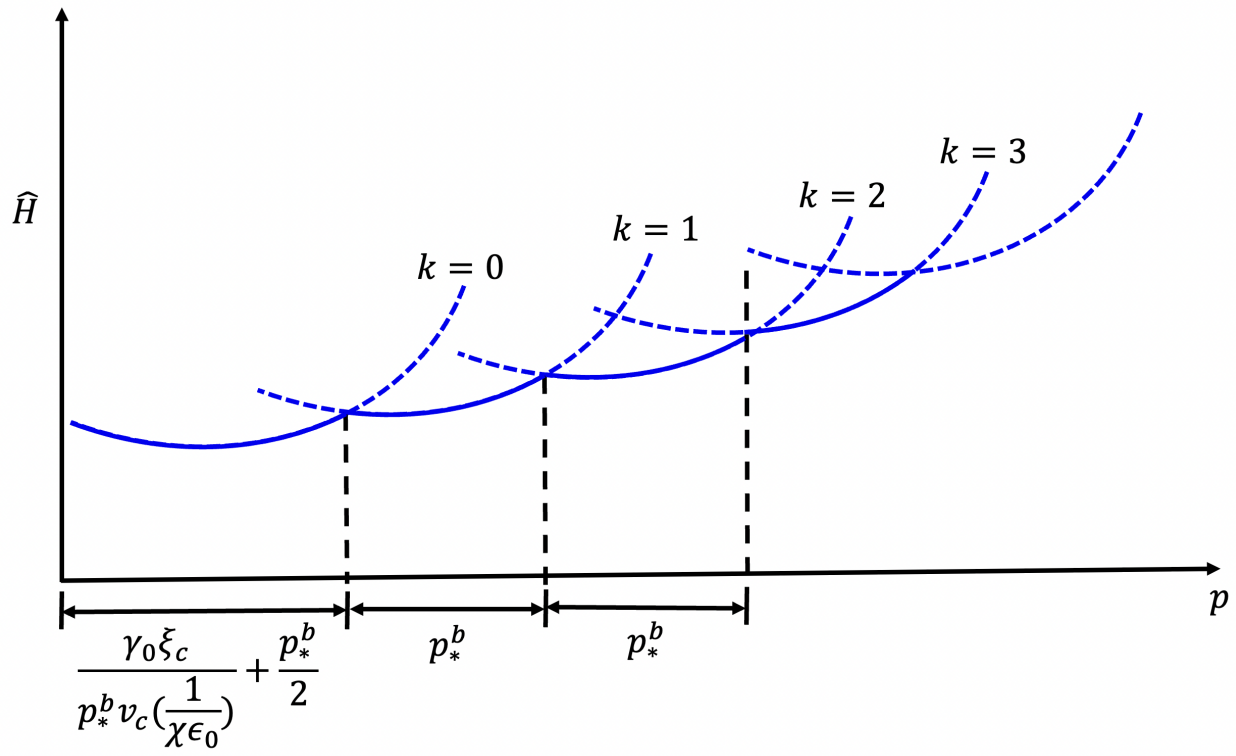


FIG. 1: Energy of a single site ($\hat{H}$; shown in solid line) plotted for different polarization ($p$) values. Each parabola corresponds to a different quantized state of breakdown polarization $p^b$.

In the absence of thermal fluctuations, we claim that the equilibrium polarization state of each site under the application of the external electric field $\bar{E}$ is obtained by minimizing the total energy with respect to polarization $(p^{nb}, p^b)$ as [1]:

$$\min\{\hat{H}(p^{nb}, p^b; \bar{E}) : p \in \mathbb{R}, p^b \in p_*^b \mathbb{Z}\}. \tag{6}$$

Figure 1 shows the total energy $\hat{H}$ in (1) plotted for different total polarization $p = p^{nb} + p^b$, where each parabola corresponds to different discretized states of breakdown polarization $p^b$ (i.e., different $k \in \mathbb{Z}$). The first order necessary condition for the energy minimization problem in (6), $\frac{\partial \hat{H}}{\partial p} = 0$, implies that applied electric field ($\bar{E}$) is a discontinuous and piecewise linear function of polarization ($p$), given by:

$$\bar{E} = \begin{cases} \left(\dfrac{1}{\chi\epsilon_0}\right) p & \text{if } 0 < p < (\chi\epsilon_0)E_{Br} + \dfrac{1}{2}p_*^b \\ \left(\dfrac{1}{\chi\epsilon_0}\right)(p - kp_*^b) & \text{if } (\chi\epsilon_0)E_{Br} + \dfrac{2k-1}{2}p_*^b \\ & \quad < p < (\chi\epsilon_0)E_{Br} + \dfrac{2k+1}{2}p_*^b \\ & k = 1, 2, 3, \cdots, \end{cases} \tag{7}$$

which is illustrated in Figure 2 in the main paper. The electric field

$$E_{Br} = \frac{\gamma_0 \xi_c}{v_c p_*^b} \tag{8}$$

may be identified as the critical electric field for driving the site over the energy barrier $\gamma$. It is also the breakdown electric field of the material in the absence of (thermal or structural) fluctuations (i.e., at temperature $T = 0K$).

## FREE ENERGY OF A LATTICE MODEL

To transition from a microscopic description to a macroscopic understanding of dielectric breakdown, we now develop a statistical mechanical framework to evaluate the coarse-grained free energy of the system. Consider a macroscopic dielectric body of characteristic size L in $\mathbb{R}^d$. This macroscopic sample is discretized into $N = (L/\xi_c)^d$ distinct element sites, each site corresponding to a coarse-grained micro-region of the material. The states of each site are described by two variables: a non-breakdown polarization component $p_i^{nb}$ and a breakdown polarization component $p_i^b$. These values are sampled from discrete admissible space [1]:

$$\mathbb{S} = \mathbb{S}^{nb} \times \mathbb{S}^b, \qquad \mathbb{S}^{nb} := p_0\mathbb{Z}, \qquad \mathbb{S}^b := p_*^b\mathbb{Z}. \tag{9}$$

Here, $p_0$ ($0 < p_0 \ll p_*^b$) is a positive constant that serves as a fine-grained resolution for the non-breakdown polarization, and $\mathbb{S}$ is the collection of microstates for a representative element site. The configurational space for microstates of the entire sample with $N$ element sites is given by [1]

$$\Omega = \mathbb{S}^N. \tag{10}$$

Alternately, microstate of the system $q \in \Omega$ contains $N$ pairs of $(p_i^{nb}, p_i^b) \in \mathbb{S}$, where $i$ is the label for different element sites. Suppose that $P(q)$ is the probability that the system is at the microstate $q$. Then, the statistical averages or expectations of non-breakdown and breakdown polarization at the $i^{th}$ element site can be written as [1]:

$$\begin{aligned} (\bar{p}_i^{nb}, \bar{p}_i^b) &= (\langle p_i^{nb}(q) \rangle, \langle p_i^b(q) \rangle) \\ &= (\sum_{q \in \Omega} p_i^{nb}(q)P(q), \sum_{q \in \Omega} p_i^b(q)P(q)), \end{aligned}$$

and the macroscopic non-breakdown and breakdown polarization are defined as the averages:

$$(\bar{p}^{nb}, \bar{p}^b) = \frac{1}{N}\sum_{i=1}^{N}(\bar{p}_i^{nb}, \bar{p}_i^b). \tag{11}$$

We postulate the Hamiltonian for the dielectric body as:

$$
\begin{aligned}
& H(q; \bar{E}) = \left( \sum_{i=1}^{N} \hat{H}_i \right) + H^{\text{int}}(q), \\
& \hat{H}_i(p_i^{nb}, p_i^{b}; \bar{E}) = v_c \left[ \frac{1}{2} \left( \frac{1}{\chi \epsilon_0} \right) (p_i^{nb})^2 - \bar{E} p_i \right] \\
& + \gamma(p_i^{b}) \xi_c,
\end{aligned}
\tag{12}
$$

where $\bar{E}$ is the applied external electric field (experienced by all element sites), $\hat{H}_i$ includes local energy contribution for any $i^{th}$ element site, and $H^{\text{int}}(q)$ represents the interaction energy between all element sites withing the dielectric body.

We now employ the approach of statistical mechanics, following [1], to pass from the microscopic model described by the Hamiltonian (12) to a macroscopic coarse-grained model, and postulate the following:

1. The spatial distribution of fluctuations across the dielectric medium is assumed to be macroscopically uniform. These fluctuations—arising not only from thermal motion but also from intrinsic structural disorder such as defects or compositional heterogeneities—are collectively represented by a single effective parameter denoted as temperature $T$. Within this statistical framework, $T$ does not necessarily correspond to the physical temperature in a thermodynamic sense, but rather as a phenomenological measure of stochastic variability at the microscale. [7] The energetically relevant quantity in this context is the product $k_B T$, where $k_B$ is the Boltzmann constant. This generalized interpretation of temperature has been employed in a range of physical systems, including models of plastic deformation [1], biological soft matter [8], and glassy or granular materials.

2. In quasi-static processes of polarization of the material by applied electric field $\bar{E}$, the dielectric body may exchange energy with the environment and stay in instantaneous equilibrium at temperature $T$. Under such conditions, the probability distribution over microscopic configurations adheres to the Maxwell-Boltzmann form, governed by the effective temperature $T$.

Building on these assumptions, we model the system using a canonical ensemble framework at fixed effective temperature $T$. Within this statistical description, the probability $P(q)$ of observing a particular microstate $q$ is governed by the Maxwell–Boltzmann distribution [1]: ($\beta = 1/k_B T$ )

$$
P(q) = \frac{e^{-\beta H(q; \bar{E})}}{Z} \qquad (\forall \, s \in \Omega), \tag{13}
$$

where

$$
\begin{aligned}
& Z(\beta, N, \bar{E}) = \sum_{q \in \Omega} e^{-\beta H(q; \bar{E})} \\
& = \sum_{q \in \Omega} e^{-\beta H^{\text{int}}(q)} e^{-\beta \sum_{i=1}^{N} \left\{ v_c \left[ \frac{1}{2} \left( \frac{1}{\chi \epsilon_0} \right) (p_i^{nb})^2 - \bar{E} p_i \right] + \gamma(p_i^{b}) \xi_c \right\}}
\end{aligned}
\tag{14}
$$

is the partition function. Moreover, the free energy of the system is given by [1]

$$
F(\beta, N, \bar{E}) = -k_B T \log Z(\beta, N, \bar{E}). \tag{15}
$$

By differentiating, we obtain the familiar thermodynamic relation:

$$
\begin{aligned}
-\frac{\partial F(\beta, N, \bar{E})}{\partial \bar{E}} &= \sum_{q \in \Omega} \left[ \frac{e^{-\beta H(q; \bar{E})}}{Z} v_c \sum_{i=1}^{N} p_i(q) \right] \\
&= \frac{V}{N} \sum_{i=1}^{N} \langle p_i \rangle = V \bar{p},
\end{aligned}
\tag{16}
$$

where $V = N v_c$ is the total volume of the dielectric body. Taking another derivative of the above equation, we obtain [1]

$$
\begin{aligned}
\frac{V \epsilon_0}{\left( \frac{1}{\chi} \right)^{\text{eff}}} &:= -\frac{\partial^2 F}{\partial \bar{E}^2} \\
&= \beta \sum_{q \in \Omega} \left\{ \frac{e^{-\beta H(q; \bar{E})}}{Z} \left[ v_c \sum_{i=1}^{N} p_i(q) \right]^2 \right\} \\
&- \beta \sum_{q \in \Omega} \left\{ \frac{e^{-\beta H(q; \bar{E})}}{Z} v_c \sum_{i=1}^{N} p_i(q) \right\}^2 \\
&= \frac{\beta V^2}{N^2} \sum_{i=1}^{N} [\langle p_i^2 \rangle - \langle p_i \rangle^2] \geq 0,
\end{aligned}
\tag{17}
$$

where the dimensionless quantity $\left( \frac{1}{\chi} \right)^{\text{eff}} = \left( \frac{1}{\chi} \right)^{\text{eff}} (\beta, N, \bar{E})$ is in general different from the inverse electric susceptibility $\left( \frac{1}{\chi} \right)$ used in the Hamiltonian (12). It depends on the temperature $\beta$, size $N$, and external electric field $\bar{E}$, and it could be identified as the macroscopic inverse electric susceptibility of the material measured in a laboratory. It is straightforward to obtain the effective dielectric constant ($\epsilon_r^{\text{eff}}$), also known as effective relative permittivity, as:

$$
\epsilon_r^{\text{eff}}(\beta, N, \bar{E}) = \left( \left( \frac{1}{\chi} \right)^{\text{eff}} \right)^{-1} + 1. \tag{18}
$$

Additionally, the entropy can be obtained using Gibbs-Shannon's formula [1]:

$$S = -k_B \sum_{q\in\Omega} P(q) \log P(q) = -\frac{\partial F}{\partial T}, \tag{19}$$

and the internal energy can be obtained as [1]

$$\begin{aligned}
U &= \langle H(q) \rangle \\
&= \Big\langle \sum_{i=1}^{N} \Big\{ v_c \Big[ \frac{1}{2} \left( \frac{1}{\chi\epsilon_0} \right) (p_i^{nb})^2 - \bar{E} p_i \Big] + \gamma(p_i^b)\xi_c \Big\} \Big\rangle \\
&+ \langle H^{\text{int}}(q) \rangle.
\end{aligned} \tag{20}$$

While the thermodynamic relation derived in (16) and the convexity of the free energy in (17) $\big(\bar{E} \mapsto F(\beta, N, \bar{E})\big)$—are standard features of equilibrium statistical mechanics, their direct application to dielectric breakdown requires special care. Once breakdown polarization is triggered, it represents an irreversible process accompanied by energy dissipation. This irreversibility implies that the breakdown contribution to the system's energy is not recoverable. To incorporate this feature, we partition the internal energy into four distinct components [1]:

$$\begin{aligned}
U &= \langle H(q) \rangle \\
&= \left\langle \sum_{i=1}^{N} \left\{ v_c \left[ \frac{1}{2} \left( \frac{1}{\chi\epsilon_0} \right) (p_i^{nb})^2 - \bar{E} p_i \right] + \gamma(p_i^b)\xi_c \right\} \right\rangle \\
&+ \langle H^{\text{int}}(q) \rangle \\
&= U^{nb} - \bar{E}\bar{p}V + U^{\text{dsp}} + U^{\text{int}},
\end{aligned} \tag{21}$$

where

$$\begin{aligned}
U^{nb} &= \Big\langle \sum_{i=1}^{N} v_c \frac{1}{2} \left( \frac{1}{\chi\epsilon_0} \right) (p_i^{nb})^2 \Big\rangle, \\
U^{\text{dsp}} &= \Big\langle \sum_{i=1}^{N} \gamma(p_i^b)\xi_c \Big\rangle, \qquad U^{\text{int}} = \langle H^{\text{int}}(q) \rangle
\end{aligned}$$

represents the non-breakdown, dissipated, and interaction energy, respectively.

## NON-INTERACTION MODEL (IDEAL DIELECTRIC BREAKDOWN)

We now study the implications of the statistical model presented in the previous section.

### Free energy

First, we obtain an expression for the free energy for the non-interaction case, following the steps in [1] for the mechanical case. For completeness, we present the derivation below. Upon setting $H^{\text{int}}(q) \equiv 0$, we arrive at a simplified non-interaction model, in which case the total partition function takes the form [1]:

$$Z = Z_1^N,$$

where the partition function for a single element site, by (9), can be written as

$$\begin{aligned}
Z_1 &= \sum_{(p^{nb},p^b)\in\mathbb{S}} e^{-\beta \hat{H}(p^{nb},p^b;\bar{E})} \\
&= \sum_{(p^{nb},p^b)\in\mathbb{S}} e^{-\beta \left\{ v_c \left[ \frac{1}{2} \left( \frac{1}{\chi\epsilon_0} \right) (p^{nb})^2 - \bar{E}p \right] + \gamma(p^b)\xi_c \right\}} \\
&= \left( \sum_{j\in\mathbb{Z}} e^{-\beta \left[ \gamma(jp_*^b)\xi_c - jv_c\bar{E}p_*^b \right]} \right) \\
&\left( \sum_{k\in\mathbb{Z}} e^{-\beta v_c \left[ \frac{1}{2} \left( \frac{1}{\chi\epsilon_0} \right) (kp_0)^2 - \bar{E}(kp_0) \right]} \right).
\end{aligned} \tag{22}$$

Converting the summation over $k \in \mathbb{Z}$ into an integral, we obtain [1]

$$\begin{aligned}
Z_1^{nb} &= \frac{1}{p_0} \int_{\mathbb{R}} e^{-\beta v_c [\frac{1}{2} \left( \frac{1}{\chi\epsilon_0} \right) (p^{nb})^2 - \bar{E}p^{nb}]} dp^{nb} \\
&= \frac{1}{p_0} e^{\frac{\beta v_c \bar{E}^2}{2\left(\frac{1}{\chi\epsilon_0}\right)}} \sqrt{\frac{2\pi}{\beta v_c \left( \frac{1}{\chi\epsilon_0} \right)}}.
\end{aligned} \tag{23}$$

Therefore, the partition function can be written, similar to one expressed in [1], as

$$Z_1 = Z_1^{nb} Z_1^b, \quad Z_1^b := \sum_{j\in\mathbb{Z}} e^{-\beta \left[ \gamma(jp_*^b)\xi_c - jv_c\bar{E}p_*^b \right]}. \tag{24}$$

In other words, the partition function is simply the product of the partition function $Z_1^{nb}$ associated with non-breakdown polarization and the partition function $Z_1^b$ associated with breakdown polarization. As a result, using (15), (23) and (24), the free energy for the non-interaction model can be expressed as [1]:

$$\begin{aligned}
F_{ni}(\beta, N, \bar{E}) &= -k_B T \log(Z_1)^N \\
&=: F^{nb}(\beta, N, \bar{E}) + F_{ni}^b(\beta, N, \bar{E}),
\end{aligned} \tag{25}$$

where

$$
\begin{aligned}
F^{nb}(\beta, N, \bar{E}) &= -k_B T N \log Z_1^{nb} \\
&= -\frac{V \bar{E}^2}{2\left(\frac{1}{\chi\epsilon_0}\right)} - \frac{N}{2} k_B T \log T + const, \\
F_{ni}^{b}(\beta, N, \bar{E}) &= -k_B T N \log Z_1^{b}.
\end{aligned}
\tag{26}
$$

We now specify the functional form of the energy barrier force $\gamma = \gamma(p^b)$. As discussed earlier, this function reflects the underlying microscopic mechanisms responsible for initiating breakdown polarization and has to be introduced phenomenologically as part of the model's constitutive assumptions. For physical insight, we begin with the minimal model, where the energy barrier force is given by (3). This minimum model will give rise to the behavior of ideal dielectric breakdown and other dielectric breakdown properties that are compared reasonably well with experiments. To see this, we notice that the partition function (24) associated with breakdown polarization for the minimum model, $Z_1^b$, can be written as

$$
\begin{aligned}
Z_1^b = 1 &+ \sum_{j=1}^{+\infty} e^{-j v_c \beta p_*^b \left(\frac{\gamma_0 \xi_c}{v_c p_*^b} - \bar{E}\right)} \\
&+ \sum_{j=-1}^{-\infty} e^{j v_c \beta p_*^b \left(\frac{\gamma_0 \xi_c}{v_c p_*^b} + \bar{E}\right)}.
\end{aligned}
\tag{27}
$$

If

$$
|\bar{E}| < E_{Br} := \frac{\gamma_0 \xi_c}{v_c p_*^b}, \tag{28}
$$

the sum of an infinite geometric series in (27) can be analytically evaluated, following [1], to obtain

$$
\begin{aligned}
Z_1^b &= 1 + \frac{1}{e^{\beta v_c p_*^b(-\bar{E}+E_{Br})} - 1} + \frac{1}{e^{\beta v_c p_*^b(\bar{E}+E_{Br})} - 1} \\
&= 1 + \frac{1}{e^{(1-\hat{E})/\hat{T}} - 1} + \frac{1}{e^{(1+\hat{E})/\hat{T}} - 1},
\end{aligned}
\tag{29}
$$

where the nondimensional temperature $\hat{T}$ and applied electric field $\hat{E}$ are defined as [1]

$$
\hat{T} = \frac{k_B T}{v_c p_*^b E_{Br}} = \frac{k_B T}{\gamma_0 \xi_c} \qquad \text{and} \qquad \hat{E} = \frac{\bar{E}}{E_{Br}}. \tag{30}
$$

The free energy of the system is given by (25) and (26), with the breakdown part of the free energy given by [1]

$$
\begin{aligned}
&F_{ni}^b(\beta, N, \bar{E}) \\
&= -k_B T N \log \left[ 1 + \frac{1}{e^{(1-\hat{E})/\hat{T}} - 1} + \frac{1}{e^{(1+\hat{E})/\hat{T}} - 1} \right].
\end{aligned}
\tag{31}
$$

## Macroscopic polarization response

The dielectric breakdown properties of the sample are completely determined by a thermodynamic potential, e.g., the free energy (25). In particular, the polarization-electric field relation in the polarization process, by (16), can be written as [1]

$$
\bar{p}_{ni} = -\frac{1}{V} \frac{\partial F_{ni}}{\partial \bar{E}} = \bar{p}^{nb} + \bar{p}_{ni}^b, \tag{32}
$$

where the macroscopic non-breakdown polarization and breakdown polarization are given by [1]

$$
\begin{aligned}
&\bar{p}^{nb} \\
&= \sum_{k,j \in \mathbb{Z}} k p_0 \frac{e^{-\beta\left\{v_c\left[\frac{1}{2}\left(\frac{1}{\chi\epsilon_0}\right)(kp_0)^2 - \bar{E} k p_0\right] + \gamma(j p_*^b)\xi_c - \bar{E} v_c j p_*^b\right\}}}{Z_1} \\
&= -\frac{1}{V} \frac{\partial F^{nb}}{\partial \bar{E}} = \frac{\bar{E}}{\left(\frac{1}{\chi\epsilon_0}\right)} \qquad \text{(using (26))}, \\
&\bar{p}_{ni}^b \\
&= \sum_{k,j \in \mathbb{Z}} j p_*^b \frac{e^{-\beta\left\{v_c\left[\frac{1}{2}\left(\frac{1}{\chi\epsilon_0}\right)(kp_0)^2 - \bar{E} k p_0\right] + \gamma(j p_*^b)\xi_c - \bar{E} v_c j p_*^b\right\}}}{Z_1} \\
&= -\frac{1}{V} \frac{\partial F_{ni}^b}{\partial \bar{E}} \\
&=: p_*^b \omega(\hat{E}, \hat{T}) \qquad \text{(using (31))}.
\end{aligned}
\tag{33}
$$

where $\omega(\hat{E}, \hat{T})$ has the physical interpretation as the number of "*polarizons*" induced by the normalized electric field $\hat{E}$ and temperature $\hat{T}$, and is given by [1]

$$
\omega(\hat{E}, \hat{T}) = \frac{\sinh(\hat{E}/\hat{T})}{\cosh(1/\hat{T}) - \cosh(\hat{E}/\hat{T})}. \tag{34}
$$

*"Polarizons"* can be thought of as quasi-particles that are excited by an applied field to carry the flow of breakdown polarization in the dielectric. We highlight that this form of $\omega(\hat{E}, \hat{T})$ is identical to "plaston" quasi-particles introduced in [1] for the flow of metal plasticity, signifying universality in the emerging macroscopic behavior using statistical mechanics.

## Macroscopic dielectric constant

The macroscopic inverse electric susceptibility defined by (17) can be written as

$$
\begin{aligned}
&\left(\frac{1}{\chi}\right)^{\text{eff}} (\hat{E}, \hat{T}) = -V \epsilon_0 \left(\frac{\partial^2 F_{ni}}{\partial \bar{E}^2}\right)^{-1} \\
&= \left(\frac{1}{\chi}\right) \left(1 + \frac{p_*^b}{\chi \epsilon_0 E_{Br} \hat{T}} \varphi(\hat{E}, \hat{T})\right)^{-1}.
\end{aligned}
\tag{35}
$$

The macroscopic effective dielectric constant defined by (18) can be written using (35) as

$$\epsilon_r^{\text{eff}}(\hat{E}, \hat{T}) = \chi \left( 1 + \frac{p_*^b}{\chi \epsilon_0 E_{Br} \hat{T}} \varphi(\hat{E}, \hat{T}) \right) + 1, \quad (36)$$

where [1]

$$\varphi(\hat{E}, \hat{T}) = \frac{\cosh(1/\hat{T}) \cosh(\hat{E}/\hat{T}) - 1}{\left( \cosh(1/\hat{T}) - \cosh(\hat{E}/\hat{T}) \right)^2}. \quad (37)$$

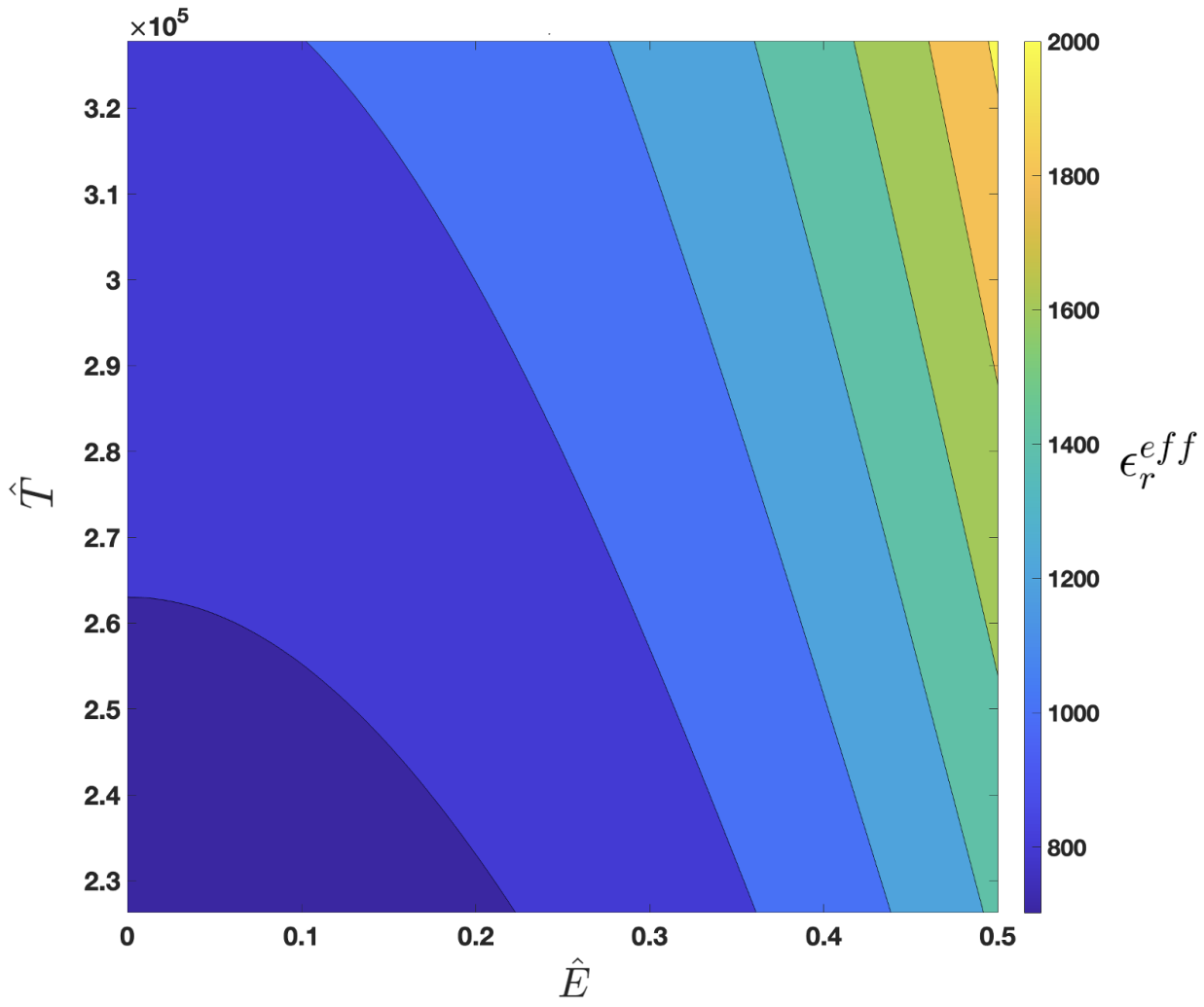



FIG. 2: Contours of effetive dielectric constant $\epsilon_r^{\text{eff}}$ on $\hat{E}$-$\hat{T}$ plane for non-interaction model. The independent parameters for the non-interaction model are considered as $\xi_c = 1nm$, $E_{Br} = 34\ kV/mm$, $p_*^b = 4 \times 10^{-7}\ \mu C/mm^2$, $\chi = 100$. These parameters are fitted to match the non-interaction model prediction for applied electric field $\bar{E}$ vs polarization $\bar{p}$ curve with the experimental data for $BaTiO_3$ material with $0.25\ mm$ sample thickness at room temperature ($T = 300K$) [9]. In this plot, the range of $\hat{T}$ corresponds to temperature $T \in [-50, 50]\ ^0C$, and the range of $\hat{E}$ corresponds to applied electric field $\bar{E} \in [0, 17]\ \mu C/mm^2$, well within the no dielectric breakdown regime for $BaTiO_3$ [10]. The model prediction for dielectric constant matches both quantitatively and qualitatively with the experimentally observed values for $BaTiO_3$ [9].

We fit our model with the experimental data [9] for $BaTiO_3$ material with $0.25\ mm$ thickness sample at room temperature ($T = 300\ K$). We match the applied electric field $\bar{E}$ vs polarization $\bar{p}$ curve for $BaTiO_3$ material using the model and experiments. Specifically, we fit the model parameters for the non-interaction case such that near the dielectric breakdown ($\bar{E} \sim 17\ kV/mm$), the polarization using the non-interaction model (see Figure 3) is equal to $\bar{p} \sim 0.19\ \mu C/mm^2$, matching with the experimentally observed value (Fig. 4 in [9]).

Figure 2 shows the plot of macroscopic effective dielectric constant $\epsilon_r^{\text{eff}}$ on $\hat{E}$-$\hat{T}$ plane obtained using (36). The range of temperature $\hat{T}$ in this plot corresponds to $T \in [-50, 50]\ ^0C$. Also, the range of applied electric field $\hat{E}$ in this plot corresponds to $\bar{E} \in [0, 17]\ \mu C/mm^2$, well within the no dielectric breakdown regime for $BaTiO_3$ [10]. We observe that the range of dielectric constant obtained using the model matches with the experimentally observed values for $BaTiO_3$ for a physiological temperature and applied electric field [9]. For a fixed temperature $\hat{T}$, the macroscopic dielectric constant $\epsilon_r^{\text{eff}}$ increases as we increase the applied electric field $\bar{E}$. In addition, for a fixed applied electric field $\bar{E}$, the macroscopic dielectric constant $\epsilon_r^{\text{eff}}$ increases as we increase the temperature $\hat{T}$. This trend qualitatively matches the experimental observations for $BaTiO_3$ [9].

## Thermo-dielectric breakdown (few regions on $\hat{E} - \hat{T}$ plane)

The thermodynamic relations (32)-(37), in spite of being closed-form, are not amenable to physical interpretations. To relate to the classical description of thermo-dielectric breakdown, we explore a few regions on $\hat{E}$-$\hat{T}$ plane where the predicted thermo-dielectric breakdown relations are particularly simple.

1. **Temperature-dependence of dielectric constant.**

   The macroscopic dielectric constant $\epsilon_r^{\text{eff}}$ defined by (36) in general depends on the temperature, size, and applied electric field. We obtain the temperature dependence of dielectric constant at the zero applied electric field as

$$\begin{aligned} &\epsilon_r^{\text{eff}}(\hat{E}, \hat{T}) \Big|_{\bar{E}=0} \\ &= \chi \left( 1 + \frac{p_*^b}{\chi \epsilon_0 E_{Br} \hat{T}} \, \frac{1}{\cosh(1/\hat{T}) - 1} \right) + 1. \end{aligned} \quad (38)$$

2. **Breakdown temperature.**
   In the regime of high temperature and small applied electric field, i.e.,

$$\hat{T} \gg 1 \qquad \text{and} \qquad 0 < \hat{E} \ll 1, \quad (39)$$

by (35) we have

$$
\begin{aligned}
&\left(\frac{1}{\chi}\right)^{\text{eff}} (\hat{E}, \hat{T})\bigg|_{\bar{E}=0} \\
&= \left(\frac{1}{\chi}\right) \left(1 + \frac{p_*^b}{\chi\epsilon_0 E_{Br}\hat{T}} \varphi(0, \hat{T})\right)^{-1} \\
&\approx \left(\frac{1}{\chi}\right) \left(1 + \frac{2k_B T}{v_c \chi\epsilon_0 E_{Br}^2}\right)^{-1}.
\end{aligned}
\tag{40}
$$

We identify the breakdown temperature $T_{Br}$ as the temperature when inverse electrical susceptibility $\left(\frac{1}{\chi}\right)^{\text{eff}}$ is negligible. Empirically, we may obtain an expression for the breakdown temperature $T_{Br}$ by setting $\left(\frac{1}{\chi}\right)^{\text{eff}} \sim \left(\frac{1}{\chi}\right)^{\text{eff}} \left(\frac{1}{C_1}\right)$ for some large number $C_1$, i.e.,

$$
\begin{aligned}
&\frac{2k_B T_{Br}}{v_c \chi\epsilon_0 E_{Br}^2} \sim C_1 \\
&\Rightarrow T_{Br}\bigg|_{\bar{E}=0} \sim C_1 \frac{v_c \chi\epsilon_0 E_{Br}^2}{2k_B}.
\end{aligned}
\tag{41}
$$

3. **Breakdown electric field.**
For high applied electric field ($\hat{E} \gg 1$) and high temperature ($\hat{T} \gg 1$) in the sense that

$$
\beta v_c p_*^b (-\bar{E} + E_{Br}) = \frac{1 - \hat{E}}{\hat{T}} \ll 1, \tag{42}
$$

the inverse electric susceptibility relation (35) is well approximated upto a leading order term by

$$
\left(\frac{1}{\chi}\right)^{\text{eff}} \approx \left(\frac{1}{\chi}\right) \left(1 + \frac{p_*^b \hat{T}}{\chi\epsilon_0 E_{Br}(1 - \hat{E})^2}\right)^{-1}. \tag{43}
$$

We identify the macroscopic breakdown electric field $\bar{E}_{Br}$ as the applied electric field when inverse electrical susceptibility $\left(\frac{1}{\chi}\right)^{\text{eff}}$ is negligible. We may empirically obtain an expression for the breakdown electric field $\bar{E}_{Br}$ by setting $\left(\frac{1}{\chi}\right)^{\text{eff}} \sim \left(\frac{1}{\chi}\right)^{\text{eff}} \left(\frac{1}{C_2}\right)$ for some large number $C_2$, i.e.,

$$
\bar{E}_{Br}\bigg|_{\hat{T} \gg 1} \approx E_{Br} \left[1 - \left(\frac{p_*^b \hat{T}}{\chi\epsilon_0 E_{Br} C_2}\right)^{1/2}\right] \tag{44}
$$

The quantities derived above can be numerically evaluated by selecting appropriate values for the empirical parameters $C_1$ and $C_2$, along with model-specific parameters calibrated against experimental observations (as described in the context of Figure 2). This framework also offers a way to validate the model by comparing its predictions such as the dielectric constant, breakdown temperature, and breakdown electric field with the experimental data and numerical simulations.

From the above discussions, we see that the minimal non-interacting model is capable of capturing the essential macroscopic features of ideal dielectric breakdown, yielding both qualitative and quantitative agreement with experimental trends. The model can be extended to incorporate additional physical effects such as polarization hardening, softening phenomena, or contributions from defect states by adopting more elaborate functional forms for the breakdown polarization energy barrier force $\gamma = \gamma(p^b)$.

## INTERACTION MODEL

This section outlines the formulation of the interaction model for dielectric breakdown, following [1]. While the non-interacting framework captures essential aspects of dielectric breakdown, it omits several key physical features. Because of dipolar interactions, breakdown polarizations at different spatial sites would interact with each other and with non-breakdown polarizations. It is insurmountable to rigorously account for interactions between polarizations from the first principles or an atomistic model. Therefore, within our coarse-grained statistical model, the breakdown polarization is interpreted broadly to represent all non-recoverable polarization processes arising from breakdown phenomena. From a statistical perspective, it is reasonable to assume that the interaction between breakdown polarizations at distinct sites is both homogeneous and isotropic, implying that the corresponding interaction energy depends solely on the spatial separation between the interacting sites [1, 11, 12]:

$$
H^{\text{int}}(\{p_i^b\}) = \frac{1}{2} \sum_{ij} J_{ij} p_i^b p_j^b, \tag{45}
$$

where the interaction coefficients are given by

$$
J_{ij} = J(r_{ij}),
$$

where $r_{ij}$ is the distance between two interacting element sites $i$ and $j$. For ease of notation, we define $J(0) = 0$ to avoid singularity. We could include more terms in the Hamiltonian to account for interactions between non-breakdown polarizations and breakdown polarizations, and/or set the interaction coefficients $J_{ij}$ as random variables. However, for the purposes of this work, we focus on a minimal yet representative interaction model that considers only pairwise interaction couplings between breakdown polarizations at different sites for predictive modeling.

For brevity and to facilitate later analysis, we introduce, in a continuum setting, the number density $\rho(\mathbf{x})$, and its statistical average $\bar{\rho}(\mathbf{x})$, expressed in units of breakdown polarization resolution $p_*^b$. Specifically, $\rho(\mathbf{x})$ is a smooth function that satisfies the relation [1]

$$p_i^b = p_*^b v_c \rho(\mathbf{x}_i), \tag{46}$$

and we denote the field emerging via pairwise dipolar interactions between different sites by $\left(\bar{p}_i^b = \langle p_i^b \rangle = p_*^b v_c \bar{\rho}(\mathbf{x}_i)\right)$ [1]

$$\begin{aligned}
\phi_i &= \phi(\mathbf{x}_i) = \frac{1}{v_c} \sum_{j=1}^{N} J_{ij} p_j^b, \\
\bar{\phi}_i &= \langle \phi_i \rangle = \frac{1}{v_c} \sum_{j=1}^{N} J_{ij} \bar{p}_j^b = p_*^b \sum_{j=1}^{N} J_{ij} \bar{\rho}_j.
\end{aligned} \tag{47}$$

Then we rewrite the interaction energy (45) as [1]

$$\begin{aligned}
H^{\text{int}} &= \frac{1}{2} \sum_{ij} J_{ij} p_i^b p_j^b = \frac{v_c}{2} \sum_i p_i^b \phi(\mathbf{x}_i) \\
&= \frac{v_c}{2} \sum_i (p_i^b - \bar{p}_i^b + \bar{p}_i^b)(\phi(\mathbf{x}_i) - \bar{\phi}(\mathbf{x}_i) + \bar{\phi}(\mathbf{x}_i)) \\
&= v_c \sum_i \left[ \frac{1}{2} (p_i^b - \bar{p}_i^b)(\phi_i - \bar{\phi}_i) + p_i^b \bar{\phi}_i - \frac{1}{2} \bar{p}_i^b \bar{\phi}_i \right] \\
&\text{(using } \sum_i p_i^b \bar{\phi}_i = \sum_i \bar{p}_i^b \phi_i \text{ from (47)).}
\end{aligned} \tag{48}$$

## Mean-field approximation

Under the mean-field approximation, we disregard the first term on the right-hand side of (48), namely, the term pertaining to the fluctuation of the breakdown polarizations at each site. The effective Hamiltonian with mean-field approximation can be written as (Cf. (10)) [1]

$$\begin{aligned}
H^{\text{eff}}(q; \bar{E}) = \sum_{i=1}^{N} &\left\{ v_c \left[ \frac{1}{2} \left( \frac{1}{\chi \epsilon_0} \right) (p_i^{nb})^2 - \bar{E} p_i^{nb} \right] \right. \\
&\left. + \gamma(p_i^b) \xi_c - v_c \bar{E}_i^{\text{eff}} p_i^b - \frac{1}{2} v_c \bar{\phi}_i \bar{p}_i^b \right\} \qquad \forall\, q \in \Omega,
\end{aligned} \tag{49}$$

where the effective applied electric field at the $i^{th}$ site is given by

$$\bar{E}_i^{\text{eff}} = \bar{E} - \bar{\phi}_i.$$

Following calculations in (22), we obtain the partition function as [1]:

$$\begin{aligned}
&Z(\beta, N, \bar{E}) \\
&= \sum_{(p_1^{nb}, p_1^b) \in \mathbb{S}} \cdots \sum_{(p_N^{nb}, p_N^b) \in \mathbb{S}} e^{-\beta H^{\text{eff}}(q; \bar{E})} \\
&= \sum_{j \in \mathbb{Z}} \sum_{k \in \mathbb{Z}} \left[ \prod_{i=1}^{N} e^{-\beta v_c \left[ \frac{1}{2} \left( \frac{1}{\chi \epsilon_0} \right) (k p_0)^2 - \bar{E}(k p_0) \right]} \right. \\
&\qquad \left. \prod_{i=1}^{N} e^{\frac{1}{2} \beta v_c \bar{\phi}_i \bar{p}_i^b} e^{-\beta \left[ \gamma(j p_*^b) \xi_c - j v_c \bar{E}_i^{\text{eff}} p_*^b \right]} \right] \\
&= (Z_1^{nb})^N \left[ \prod_{i=1}^{N} e^{\frac{1}{2} \beta v_c \bar{\phi}_i \bar{p}_i^b} Z_{1i}^b \right],
\end{aligned} \tag{50}$$

where, in parallel to (24), (27), and (29), the partition function associated with the breakdown polarization at the $i^{th}$ site can be written (for the minimum model of ideal breakdown) as [1]

$$\begin{aligned}
&Z_{1i}^b(\bar{\phi}_i; \bar{E}, \beta) \\
&= 1 + \sum_{j=1}^{+\infty} e^{-j v_c \beta p_*^b (E_{Br} - \bar{E}_i^{\text{eff}})} + \sum_{j=-1}^{-\infty} e^{j v_c \beta p_*^b (E_{Br} + \bar{E}_i^{\text{eff}})} \\
&= 1 + \frac{1}{e^{(1 - \hat{E}_i^{\text{eff}})/\hat{T}} - 1} + \frac{1}{e^{(1 + \hat{E}_i^{\text{eff}})/\hat{T}} - 1}.
\end{aligned} \tag{51}$$

Once again, the free energy of the system is obtained as

$$F = -k_B T \log Z =: F^{nb} + F^b, \tag{52}$$

where $F^{nb}$ is given by (26), and

$$\begin{aligned}
&F^b(\{\bar{\phi}_i, \bar{p}_i\}; \beta, \bar{E}) \\
&= \sum_{i=1}^{N} \left[ -\frac{1}{2} v_c \bar{\phi}_i \bar{p}_i^b - k_B T \log Z_{1i}^b \right].
\end{aligned} \tag{53}$$

Further, the average breakdown polarization at the $i^{th}$ element site is given by (cf., (34)) [1]

$$\begin{aligned}
&\bar{p}_i^b \\
&= \sum_{j \in \mathbb{Z}} j p_*^b \frac{e^{-\beta v_c j p_*^b (\text{sgn}(j) E_{Br} - \bar{E}_i^{\text{eff}})}}{Z_{1i}^b} \\
&= \frac{1}{v_c} \frac{\partial}{\partial \bar{\phi}_i} \left[ -k_B T \log Z_{1i}^b(\bar{\phi}_i; \bar{E}, \beta) \right] \\
&= p_*^b \omega(\hat{E}_i^{\text{eff}}, \hat{T}),
\end{aligned} \tag{54}$$

where $\hat{E}_i^{\text{eff}} := \frac{\bar{E} - \bar{\phi}_i}{E_{Br}}$, and the local polarization-electric field relation at the $i^{\text{th}}$ element site is given by

$$\bar{p}_i = \bar{p}^{nb} + \bar{p}_i^b, \qquad \bar{p}^{nb} = \frac{\bar{E}}{\left( \frac{1}{\chi \epsilon_0} \right)}. \tag{55}$$

By combining Eq.(54) with (47)$_2$, one can, in principle, solve for the unknown $(\bar{p}_i^b, \bar{\phi}_i)$ self-consistently in terms of the externally applied electric field $\bar{E}$. Alternatively, similar to the mechanical case in [1], equations (54) and (47)$_2$ may be interpreted as the conditions characterizing the saddle point of the following energy functional:

$$
\begin{aligned}
\Psi[\{\bar{p}_i, \bar{\phi}_i\}; \bar{E}, \beta] = \sum_{i=1}^{N} \Big[ - k_B T \log Z_{1i}^b(\bar{\phi}_i; \bar{E}, \beta) \Big] \\
+ \frac{1}{2} \sum_{i,j=1}^{N} J_{ij} \bar{p}_i^b \bar{p}_j^b - v_c \sum_{i=1}^{N} \bar{\phi}_i \bar{p}_i^b,
\end{aligned}
\tag{56}
$$

whence

$$
\begin{aligned}
\frac{\partial}{\partial \bar{\phi}_i} \Psi[\{\bar{p}_i, \bar{\phi}_i\}; \bar{E}, \beta] = 0 \quad &\Leftrightarrow \quad (54), \\
\frac{\partial}{\partial \bar{p}_i^b} \Psi[\{\bar{p}_i, \bar{\phi}_i\}; \bar{E}, \beta] = 0 \quad &\Leftrightarrow \quad (47)_2.
\end{aligned}
\tag{57}
$$

As implied by (47)$_2$, the function $\Psi[\{\bar{p}_i, \bar{\phi}_i\}; \bar{E}]$ in (56) can be recognized as an alternative form of the total free energy in (52). In addition, $\Psi[\{\bar{p}_i, \bar{\phi}_i\}; \bar{E}, \beta]$ is strictly convex (when $J_{ij} > 0$) in $\bar{p}_i$, and strictly concave in $\bar{\phi}_i$ (Cf. (17)).

To proceed, we adopt a continuum perspective by replacing the discrete summations in (56) into integrals, as used in [1]. Consider $D \subset \mathbb{R}^d$ as regular and that the summation in (47)$_2$ is over the $N$ number of grid points in $D \cap \xi_c \mathbb{Z}^d$. Then, by (51) the single summation terms in (56) can be represented as [1]

$$
\begin{aligned}
&\sum_{i=1}^{N} \Big[ - k_B T \log Z_{1i}^b(\bar{\phi}_i; \bar{E}, \beta) \Big] \longrightarrow \\
&F_\star^b[\bar{\phi}; \bar{E}, \beta] \\
&:= -\frac{k_B T}{v_c} \int_D \log[1 + \frac{1}{e^{(1-\hat{E}^{\text{eff}})/\hat{T}} - 1} + \frac{1}{e^{(1+\hat{E}^{\text{eff}})/\hat{T}} - 1}],
\end{aligned}
\tag{58}
$$

and (recall that $\bar{p}_i^b = v_c p_*^b \bar{\rho}(\mathbf{x}_i)$) [1]

$$
v_c \sum_{i=1}^{N} \bar{\phi}_i \bar{p}_i^b \quad \longrightarrow \quad v_c p_*^b \int_D \bar{\phi} \bar{\rho}.
\tag{59}
$$

We can convert the double summation interaction term in (56), i.e., $\frac{1}{2} \sum_{i,j=1}^{N} J(\mathbf{x}_i - \mathbf{x}_j) \bar{p}_i^b \bar{p}_j^b$, into a bilinear form as follows [1]:

$$
\begin{aligned}
&\frac{1}{2} \sum_{i,j=1}^{N} J(\mathbf{x}_i - \mathbf{x}_j) \bar{p}_i^b \bar{p}_j^b \\
&\longrightarrow \langle H^{\text{int}} \rangle[\bar{\rho}] = \frac{1}{2} \int_D \bar{\rho} \mathcal{A}[\bar{\rho}],
\end{aligned}
\tag{60}
$$

where $\mathcal{A}[\ ]$ denotes a self-adjoint linear operator determined by the interaction potential $J(\mathbf{x})$. Using (58)-(60), we write the variational principle corresponding to the energy functional in (56) in the continuum setting as [1]

$$
\begin{aligned}
&\min_{\bar{\rho}} \max_{\bar{\phi}} \Psi_\star[\bar{\rho}, \bar{\phi}; \bar{E}, \beta], \\
&\Psi_\star[\bar{\rho}, \bar{\phi}; \bar{E}, \beta] = F_\star^b[\bar{\phi}; \bar{E}, \beta] + \langle H^{\text{int}} \rangle[\bar{\rho}] - v_c p_*^b \int_D \bar{\phi} \bar{\rho}.
\end{aligned}
\tag{61}
$$

Since the functional $\Psi_\star$ is strictly concave and convex (when $J_{ij} > 0$) with respect to $\bar{\phi}$ and $\bar{\rho}$, respectively, the solution to the above optimization problem exists and is unique following von Neumann's min-max theorem [13].

## Interaction law

In this section, we outline the justification for modeling the interaction potential between microscopic breakdown element sites using a power-law form. We model the pairwise dipolar interaction potential $J(\mathbf{x})$ between microscopic breakdown sites using a piecewise power-law form, analogous to the long-range mechanical interactions in [1], as

$$
J(\mathbf{x}) = \begin{cases} J_{\text{core}}(\mathbf{x}) & \text{if } |\mathbf{x}| < C\xi_c, \\ \frac{\Lambda_\alpha}{|\mathbf{x}|^\alpha}; & \text{if } |\mathbf{x}| \geq C\xi_c \end{cases}
\tag{62}
$$

where $0 < C < 1$ is a dimensionless constant, and $\Lambda_\alpha$ denotes the interaction strength in the nonlocal interaction regime. We choose $\Lambda_\alpha > 0$ to model the effective *repulsive* interactions between breakdown polarizations pointing in the direction of the applied electric field for a thin dielectric sample near breakdown. The core interaction potential $J_{\text{core}}(\mathbf{x})$ could be calculated from a microscopic dipole-dipole interaction mechanism. However, since our primary interest lies in capturing size-dependent dielectric properties of a body governed by nonlocal interactions, we neglect the influence of the core interaction potential by setting $J_{\text{core}}(\mathbf{x}) \equiv 0$.

## Local interaction

We begin by examining the scenario of local interactions. When $\alpha > d + 2$, where $d$ is the spatial dimension, the interaction terms in (60) diminish rapidly with increasing separation $|\mathbf{x}_j - \mathbf{x}_i|$ between interacting sites. In this regime, it is sufficient to consider only interactions between “nearest neighbors”. Let $\mathcal{N}_i$ denote the set of nearest neighbor indices corresponding to the $i^{th}$ site.

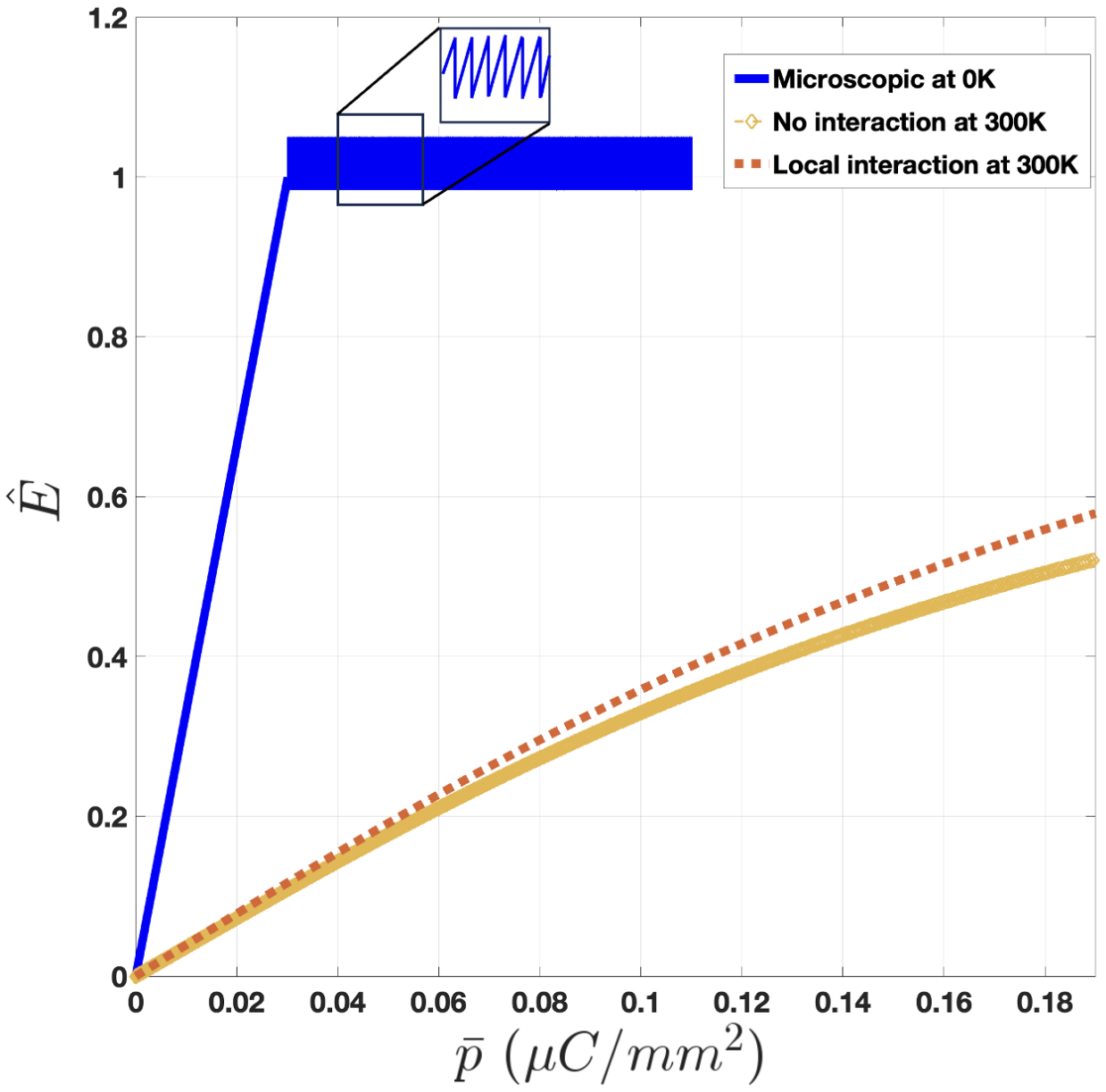


FIG. 3: Polarization response and dielectric breakdown behavior for microscopic (single element site), non-interaction, and local interaction model. The independent parameters for the non-interaction model are considered as $\xi_c = 1nm$, $E_{Br} = 34\ kV/mm$, $p_*^b = 4 \times 10^{-7}\ \mu C/mm^2$, $\chi = 100$. These parameters are fitted to match the non-interaction model prediction for applied electric field $\bar{E}$ vs polarization $\bar{p}$ curve with the experimental data for $BaTiO_3$ material with $0.25\ mm$ sample thickness at room temperature $(T = 300K)$ [9]. The independent parameters in the local interaction model (in 3-d) are considered as $q_0 = 6$, $\alpha = 5.5$, and $\Lambda_\alpha$ is chosen by setting $\frac{q_0 \Lambda_\alpha}{(\xi_c^\alpha v_c)} = 12\ m/\mu F$.

Then, $(47)_2$ simplifies to [1]:

$$\bar{\phi}(\mathbf{x}_i) \approx \frac{1}{v_c} \sum_{j \in \mathcal{N}_i} J(\mathbf{x}_i - \mathbf{x}_j) \bar{p}_j^b \approx \frac{q_0 p_*^b \Lambda_\alpha}{\xi_c^\alpha} \bar{\rho}(\mathbf{x}_i), \tag{63}$$

where $q_0$ denotes the number of nearest neighbors for an interior element site, and the final expression assumes that the coarse-grained density $\bar{\rho} = \bar{\rho}(\mathbf{x})$ varies slowly over the lengthscale $\xi_c$. The average interaction energy becomes:

$$\begin{aligned} \langle H^{\text{int}} \rangle [\bar{p}^b] &= \frac{1}{2} \sum_{i,j=1}^{N} J(\mathbf{x}_i - \mathbf{x}_j) \bar{p}_i^b \bar{p}_j^b \\ &= \frac{v_c}{2} \sum_{i=1}^{N} \bar{\phi}_i \bar{p}_i^b \to \frac{v_c q_0 (p_*^b)^2 \Lambda_\alpha}{2 \xi_c^\alpha} \int_D \bar{\rho}^2 d\mathbf{x}. \end{aligned} \tag{64}$$

Consequently, the Euler–Lagrange equations corresponding to the variational principle in (61), or equivalently, the continuum field equations associated with (57) take the following form (cf., (34)):

$$\begin{cases} v_c \bar{\rho} = \omega \left( \dfrac{\bar{E} - \bar{\phi}}{E_{Br}}, \hat{T} \right), \\ \bar{\phi} = \dfrac{q_0 p_*^b \Lambda_\alpha}{\xi_c^\alpha} \bar{\rho}. \end{cases} \tag{65}$$

We combine the two self-consistent relations in (65) into a single nonlinear equation and solve it explicitly.

Figure 3 presents the resulting macroscopic polarization response and breakdown behavior for the local interaction model at $T = 300K$, along with the results of the non-interaction model at $T = 300K$, and the microscopic model (single element site) at $T = 0K$. Under a spatially uniform applied electric field $\bar{E}$, the solution for the local interaction model remains spatially homogeneous and exhibits no size effect. Here, we identify the breakdown electric field as the applied electric field at which the macroscopic polarization $\bar{p} \sim 0.19\ \mu C/mm^2$, consistent with experimental observations for $BaTiO_3$ (see Fig. 4 in [9]). Notably, the breakdown electric field is higher in the local interaction case compared to the non-interaction case. This increase in breakdown electric field arises from the repulsive nature of inter-site interactions. Such repulsive interactions between breakdown polarizations at different element sites hinder the cooperative buildup of breakdown polarization. As a result, the dielectric body exhibits effective polarization hardening, thereby requiring a higher applied electric field to initiate breakdown.

## Nonlocal interaction

We model the interactions between breakdown polarizations across distinct micro-regions as long-range in nature, which leads to a nonlocal coarse-grained description. We express the power law exponent as $\alpha = d + 2s$, where $d$ is the spatial dimension and $s \in (0, 1)$ parameterizes the degree of nonlocality. Using (62), we have [1]

$$\begin{aligned} \bar{\phi}(\mathbf{x}_i) &= \frac{1}{v_c} \sum_{j=1}^{N} J(\mathbf{x}_i - \mathbf{x}_j) \bar{p}_i^b \\ &+ \frac{1}{v_c} \sum_{j=1}^{N} J(\mathbf{x}_i - \mathbf{x}_j) (\bar{p}_j^b - \bar{p}_i^b) \\ &\approx \kappa_D(\mathbf{x}_i) p_*^b \bar{\rho}(\mathbf{x}_i) + \frac{\Lambda_\alpha p_*^b}{v_c} \int_D \frac{\bar{\rho}(\mathbf{y}) - \bar{\rho}(\mathbf{x}_i)}{|\mathbf{y} - \mathbf{x}_i|^{d+2s}} d\mathbf{y}, \end{aligned} \tag{66}$$

where

$$\kappa_D(\mathbf{x}) = \sum_{j=1}^{N} J(\mathbf{x}_j - \mathbf{x}) \approx \sum_{\mathbf{x}_j \in D \cap \xi_c \mathbb{Z}^d} J(\mathbf{x}_j - \mathbf{x}),$$

and the integral in (66)$_2$ is conditionally integrable over a bounded domain and should be understood in the “Principal Value (P.V.)” sense. Using (46) and (54), we obtain:

$$v_c \bar{\rho} = \omega \left( \frac{\bar{E} - \bar{\phi}}{E_{Br}}, \hat{T} \right). \tag{67}$$

As observed from (34), the relation in (67) defines a monotonic mapping of the form

$$\frac{\bar{E} - \bar{\phi}}{E_{Br}} \mapsto \bar{\rho},$$

which admits an inverse. This allows us to express the applied electric field in terms of the number density via the inverse function:

$$\frac{\bar{E} - \bar{\phi}}{E_{Br}} = m(\bar{\rho}). \tag{68}$$

Here, we omit the explicit dependence on $\hat{T}$ for brevity. We highlight that the function $m : \mathbb{R} \to \mathbb{R}$ is analytic, independent of the domain $D$ of the dielectric body, and monotonically increases from $m(0) = 0$ to $m(\bar{\rho}) \to 1$ as $\bar{\rho} \to +\infty$ (Cf. (34)) [1].

### *Size effect analysis*

We now analyze the effects of nonlocal interaction, particularly on the size-dependent breakdown electric field by following [1]. As discussed in Section , the breakdown electric field can be identified by a certain threshold breakdown polarization. For instance, we choose threshold value (denoted by $\bar{p}^b_{\text{th}}$) of average breakdown polarization of the entire sample as the criterion for identifying the breakdown electric field, i.e., $\bar{E}_{Br}$ is such that the solution to (61) satisfies that

$$\frac{1}{|D|} \int_D p^b_* \bar{\rho}^*(\mathbf{x}) = \bar{p}^b_{\text{th}}. \tag{69}$$

Suppose that $D \sim O(1)$ and the threshold breakdown polarization distribution, as a solution to (61), is denoted by $\bar{\rho}^*(\mathbf{x})$. By (68), we find that the breakdown electric field for the body $D$ is given by

$$\bar{E}_{Br} = \frac{1}{|D|} \int_D \left[ E_{Br} m(\bar{\rho}^*) + \bar{\phi}[\bar{\rho}^*] \right], \tag{70}$$

where $\frac{1}{|D|} \int_D m(\bar{\rho}^*) \sim O(1)$.

To analyze the size effect, we first consider a size transformation of the body [1]:

$$D \to D_\lambda = \lambda D = \{\mathbf{y} : \mathbf{y} = \lambda \mathbf{x}, \mathbf{x} \in D\}, \tag{71}$$

where $\lambda > 0$ denotes a dimensionless size scale parameter. To remain consistent with Eq. (69), and following derivation in [1], the threshold breakdown polarization distribution would transform under the size transformation in (71) as

$$\bar{\rho}^*(\mathbf{x}) \to \bar{\rho}^*_\lambda(\mathbf{y}) = \bar{\rho}^*(\mathbf{y}/\lambda) = \bar{\rho}^*(\mathbf{x}) \quad \forall\, \mathbf{y} \in D_\lambda, \tag{72}$$

and the conjugate electric field $\bar{\phi}$ should transform as [1]

$$\begin{aligned} \bar{\phi}[\bar{\rho}^*](\mathbf{x}) \to \bar{\phi}_\lambda[\bar{\rho}^*_\lambda](\mathbf{y}) &= \lambda^{-2s} \bar{\phi}[\bar{\rho}^*](\mathbf{y}/\lambda) \\ &= \lambda^{-2s} \bar{\phi}[\bar{\rho}^*](\mathbf{x}). \end{aligned} \tag{73}$$

From (70), we conclude that the breakdown electric field should transform as

$$\begin{aligned} \bar{E}_{Br} \to \bar{E}^\lambda_{Br} &= \frac{1}{|D_\lambda|} \int_{D_\lambda} \left[ E_{Br} m(\bar{\rho}^*_\lambda) + \bar{\phi}_\lambda[\bar{\rho}^*_\lambda] \right] \\ &= \frac{\lambda^d}{|D_\lambda|} \int_D \left[ E_{Br} m(\bar{\rho}^*) + \lambda^{-2s} \bar{\phi}[\bar{\rho}^*] \right] \\ &= \frac{1}{|D|} \int_D \left[ E_{Br} m(\bar{\rho}^*) + \lambda^{-2s} \bar{\phi}[\bar{\rho}^*] \right]. \end{aligned} \tag{74}$$

When the sample is very large in size (i.e., when $\lambda \to \infty$), (74) implies that the breakdown electric field is given by

$$\bar{E}^\infty_{Br} = E_{Br} \frac{1}{|D|} \int_D m(\bar{\rho}^*) \approx E_{Br}.$$

Inserting the above equation into (74), we obtain the size-scale dependence of breakdown electric field as:

$$\bar{E}^\lambda_{Br} - \bar{E}^\infty_{Br} = \lambda^{-2s} \frac{1}{|D|} \int_D \bar{\phi}[\bar{\rho}^*]. \tag{75}$$

### *Nonlocal interaction parameter $\alpha$ for different materials*

Table I summarizes $\alpha$ value in nonlocal power law interaction scaling $\frac{1}{r^\alpha}$ obtained using the model for different materials. We find that, (except unphysical outlier values of $\alpha < 3$), the effective non-local interaction power law that must be operating between dielectric breakdown element sites in 3-d varies as $\frac{1}{r^{3.006}}$ to $\frac{1}{r^{4.332}}$ for a range of materials, including ceramics, hard polymer, and soft polymers.

TABLE I: Parameter $\alpha$ in nonlocal power law interaction scaling $1/r^{\alpha}$ for different dielectric materials.

| | Material | $\alpha$ in power law interaction $1/r^{\alpha}$ | Reference |
|---|---|---|---|
| Ceramics | $BaTiO_3$ | 3.604 | Neusel and Schneider, 2014 [14] |
| | | 3.505 | Milliken et al., 2007 [15] |
| | | 3.041 | Scott et al., 1994 [16] |
| | $TiO_2$ | 2.975 | Lee et al., 1999 [17] |
| | | 3.397 | Neusel and Schneider, 2014 [14] |
| | | 3.329 | Castro et al., 2005 [18] |
| | $Al_2O_3$ | 3.450 | Neusel and Schneider, 2014 [14] |
| | | 3.071 | Kolodzey et al., 2000 [19] |
| | | 3.006 | Li et al., 2000 [20] |
| | | 3.032 | De Wit and Crevecoeur, 1974 [21] |
| | | 3.357 | Stark, 2022 [22] |
| | | 3.321 (with electrode setup 1) | Du et al., 2025 [23] |
| | | 3.459 (with electrode setup 3) | Du et al., 2025 [23] |
| | | 3.442 (with electrode setup 5) | Du et al., 2025 [23] |
| | $SrTiO_3$ | 3.008 | Baumert et al., 1997 [24] |
| | Diamond film | 3.343 (polycrystalline) | Hessmer et al., 1994 [25] |
| | | 3.158 (heteroepitaxial) | Hessmer et al., 1994 [25] |
| | Oil impregnated paper | 3.046 | Li et al., 2016 [26] |
| Hard polymers | PMMA | 3.424 | Horn, 1975 [27] |
| | | 2.857 | Neusel and Schneider, 2014 [14] |
| | PS | 3.397 | Becker et al., 1996 [28] |
| | | 3.158 | Brehmer et al., 1983 [29] |
| | | 3.071 | Neusel and Schneider, 2014 [14] |
| | PVC | 3.587 | Neusel and Schneider, 2014 [14] |
| Soft polymers | PE | 3.375 | Oakes, 1948 [30] |
| | VHB 4910 | 3.775 (with compliant electrode) | Tröls et al., 2013 [31] |
| | | 3.278 (with 50 $\mu m$ plate electrode) | Tröls et al., 2013 [31] |
| | | 3.423 (with 5 $mm$ diameter electrode) | Tröls et al., 2013 [31] |
| | | 3.704 | Kofod et al., 2003 [32] |
| | ZruElast | 3.710 (with compliant electrode) | Tröls et al., 2013 [31] |
| | | 3.365 (with 50 $\mu m$ plate electrode) | Tröls et al., 2013 [31] |
| | PTFE | 4.332 | Kim and Shi, 2001 [33] |


[1] P. Khandagale, L. Liu, and P. Sharma, Statistical mechanics of plasticity: Elucidating anomalous size-effects and emergent fractional nonlocal continuum behavior, Journal of the Mechanics and Physics of Solids **191**, 105747 (2024).

[2] E. Garboczi, Linear dielectric-breakdown electrostatics, Physical Review B **38**, 9005 (1988).

[3] M. Sahimi, Non-linear and non-local transport processes in heterogeneous media: from long-range correlated percolation to fracture and materials breakdown, Physics Reports **306**, 213 (1998).

[4] A. Padovani, P. La Torraca, J. Strand, L. Larcher, and A. L. Shluger, Dielectric breakdown of oxide films in electronic devices, Nature Reviews Materials **9**, 607 (2024).

[5] M. Ieda, Dielectric breakdown process of polymers, IEEE Transactions on Electrical Insulation , 206 (2007).

[6] Z.-H. Shen, J.-J. Wang, J.-Y. Jiang, S. X. Huang, Y.-H. Lin, C.-W. Nan, L.-Q. Chen, and Y. Shen, Phase-field modeling and machine learning of electric-thermal-mechanical breakdown of polymer-based dielectrics, Nature communications **10**, 1843 (2019).

[7] Although we interpret temperature $T$ here as an empirical parameter, we have scaled the lengthscale of microregion unit ($\xi_c$) such that the value of temperature $T$ in our analysis stays in the physical range of absolute temperature for the material under investigation.

[8] P. Khandagale, H. Lin, L. Liu, and P. Sharma, Statistical mechanics of cell aggregates: explaining the phase transition and paradoxical piezoelectric behavior of soft biological tissues, Soft Matter (2025).

[9] Q. Hu, T. Wang, L. Zhao, L. Jin, Z. Xu, and X. Wei, Dielectric and energy storage properties of batio3–bi (mg1/2ti1/2) o3 ceramic: influence of glass addition and biasing electric field, Ceramics International **43**, 35 (2017).

[10] M. Gehringer, R. Bolat, D. Isaia, J. Roedel, and L. Fulanović, Evaluation of dielectric breakdown of batio3 by

novel indentation method, Journal of the European Ceramic Society **42**, 5652 (2022).

[11] B. Hiley and G. Joyce, The ising model with long-range interactions, Proceedings of the Physical Society **85**, 493 (1965).

[12] U. Löw, V. J. Emery, K. Fabricius, and S. A. Kivelson, Study of an ising model with competing long-and short-range interactions, Physical Review Letters **72**, 1918 (1994).

[13] J. v. Neumann, Zur theorie der gesellschaftsspiele, Mathematische annalen **100**, 295 (1928).

[14] C. Neusel and G. A. Schneider, Size-dependence of the dielectric breakdown strength from nano-to millimeter scale, Journal of the Mechanics and Physics of Solids **63**, 201 (2014).

[15] A. D. Milliken, A. J. Bell, and J. F. Scott, Dependence of breakdown field on dielectric (interelectrode) thickness in base-metal electroded multilayer capacitors, Applied physics letters **90** (2007).

[16] J. Scott, M. Azuma, C. Paz de Araujo, L. McMillan, M. Scott, and T. Roberts, Dielectric breakdown in high-$\varepsilon$ films for ulsi drams: Ii. barium-strontium titanate ceramics, Integrated ferroelectrics **4**, 61 (1994).

[17] B. H. Lee, Y. Jeon, K. Zawadzki, W.-J. Qi, and J. Lee, Effects of interfacial layer growth on the electrical characteristics of thin titanium oxide films on silicon, Applied physics letters **74**, 3143 (1999).

[18] P. Castro, C. Buchenauer, J. Gaudet, and E. Schamiloglu, Studies of dielectric breakdown under pulsed power conditions, in *2005 IEEE Pulsed Power Conference* (IEEE, 2005) pp. 978–981.

[19] J. Kolodzey, E. A. Chowdhury, T. N. Adam, G. Qui, I. Rau, J. O. Olowolafe, J. S. Suehle, and Y. Chen, Electrical conduction and dielectric breakdown in aluminum oxide insulators on silicon, IEEE Transactions on Electron Devices **47**, 121 (2000).

[20] W.-T. Li, D. R. McKenzie, W. D. McFall, Q.-C. Zhang, and W. Wiszniewski, Breakdown mechanism of al2o3 based metal-to-metal antifuses, Solid-State Electronics **44**, 1557 (2000).

[21] H. De Wit and C. Crevecoeur, The dielectric breakdown of anodic aluminum oxide, Physics Letters A **50**, 365 (1974).

[22] S. Stark, On the size dependence of the dielectric breakdown strength of solid insulators at room temperature, Journal of the European Ceramic Society **42**, 462 (2022).

[23] J. Du, T. Zhang, X. Li, L. Yang, Y. Cheng, X. Tan, M. Wang, A. Xu, and Y. Fan, Dielectric breakdown test of monolithic ceramic: Effects of electrode and sample thickness, Ceramics International **51**, 4074 (2025).

[24] B. Baumert, L.-H. Chang, A. Matsuda, T.-L. Tsai, C. Tracy, R. Gregory, P. Fejes, N. Cave, W. Chen, D. Taylor, *et al.*, Characterization of sputtered barium strontium titanate and strontium titanate-thin films, Journal of applied physics **82**, 2558 (1997).

[25] R. Hessmer, M. Schreck, S. Geier, and B. Stritzker, Correlation between breakdown voltage and structural properties of polycrystalline and heteroepitaxial cvd diamond films, Diamond and Related Materials **3**, 951 (1994).

[26] S. Li, Y. Zhu, D. Min, and G. Chen, Space charge modulated electrical breakdown, Scientific reports **6**, 32588 (2016).

[27] O. Horn, Book review: Kunststoff-handbuch (plastics handbook). vol 9. polymethacrylate (polymethacrylates). edited by r. vieweg and f. esser. carl hanser verlag, münchen 1975 (1975).

[28] G. W. Becker, D. Braun, H. Gausepohl, and R. Gellert, Kunststoff handbuch polystyrol (1996).

[29] L. Brehmer, M. Eberhardt, K. Konietzko, J. Böhm, L. Röhr, C. Lerch, and H. Winkler, Elektrische eigenschaften polymerer festkörper–physikalische grundlagen und technische anwendungen. teil ii. polymere isolatoren und dielektrika, Acta Polymerica **34**, 287 (1983).

[30] W. Oakes, The intrinsic electric strength of polythene and its variation with temperature, Journal of the Institution of Electrical Engineers-Part I: General **95**, 36 (1948).

[31] A. Tröls, A. Kogler, R. Baumgartner, R. Kaltseis, C. Keplinger, R. Schwödiauer, I. Graz, and S. Bauer, Stretch dependence of the electrical breakdown strength and dielectric constant of dielectric elastomers, Smart Materials and Structures **22**, 104012 (2013).

[32] G. Kofod, P. Sommer-Larsen, R. Kornbluh, and R. Pelrine, Actuation response of polyacrylate dielectric elastomers, Journal of intelligent material systems and structures **14**, 787 (2003).

[33] H. Kim and F. Shi, Thickness dependent dielectric strength of a low-permittivity dielectric film, IEEE Transactions on Dielectrics and Electrical Insulation **8**, 248 (2002).



\end{document}